\documentclass[12pt]{article} 
\usepackage[sectionbib]{natbib}
\usepackage{array,epsfig,fancyheadings,rotating}
\usepackage[]{hyperref}  
\usepackage{sectsty, secdot}
\sectionfont{\fontsize{12}{14pt plus.8pt minus .6pt}\selectfont}
\renewcommand{\theequation}{\thesection\arabic{equation}}
\subsectionfont{\fontsize{12}{14pt plus.8pt minus .6pt}\selectfont}

\usepackage{amsmath}
\usepackage{amssymb}
\usepackage{amsfonts}
\usepackage{multirow}
\usepackage{amsthm}
\usepackage{xcolor}

\newtheorem{theorem}{Theorem}
\newtheorem{lemma}{Lemma}

\theoremstyle{definition}

\newtheorem{example}{Example}
\newtheorem{remark}{Remark}
\begin{document}


\renewcommand{\baselinestretch}{2}

\markright{ \hbox{\footnotesize\rm Statistica Sinica
}\hfill\\[-13pt]
\hbox{\footnotesize\rm
}\hfill }

\markboth{\hfill{\footnotesize\rm Hani Aldirawi AND Niloufar Dousti Mousavi AND Jie Yang} \hfill}
{\hfill {\footnotesize\rm ZIRM} \hfill}

\renewcommand{\thefootnote}{}
$\ $\par


\fontsize{12}{14pt plus.8pt minus .6pt}\selectfont \vspace{0.8pc}
\centerline{\large\bf Model Selection and Regression Analysis for}
\vspace{2pt} 
\centerline{\large\bf Zero-inflated and Zero-altered Data}
\vspace{.4cm} 
\centerline{Hani Aldirawi$^1$, Niloufar Dousti Mousavi$^2$, Jie Yang$^3$} 
\vspace{.4cm} 
\centerline{ \it $^1$California State University-San Bernardino, $^2$University of Pittsburgh,}
\centerline{ \it $^3$University of Illinois Chicago}
 \vspace{.55cm} \fontsize{9}{11.5pt plus.8pt minus.6pt}\selectfont


\begin{quotation}
\noindent {\it Abstract:}
Modeling sparse data is challenging due to excessive number of zeros and highly skewed distributions. We develop a general framework for zero-inflated and zero-altered (hurdle) regression models for sparse responses and their associations with covariates. We derive simplified expressions for the Fisher information matrices of these models and develop Fisher information-based confidence intervals and significance tests for variable selection. We evaluate the performance of the resulting confidence intervals through numerical comparisons with percentile bootstrap intervals for ZIP and ZINB regression models. Applications to healthcare and insurance claims data demonstrate the utility of the proposed framework. In particular, the zero-inflated beta-negative binomial model (ZIBNB) with flexible $r$ provides a better fit than the competing models considered.

\vspace{9pt}
\noindent {\it Key words and phrases:}
Zero-inflated models, hurdle models, maximum likelihood estimation, Fisher information matrix, confidence intervals, sparse data.
\par
\end{quotation}\par

\def\thefigure{\arabic{figure}}
\def\thetable{\arabic{table}}

\renewcommand{\theequation}{\thesection.\arabic{equation}}

\fontsize{12}{14pt plus.8pt minus .6pt}\selectfont







\section{Introduction}
\label{sec:intro}

Sparse or zero-inflated data  arise naturally from a rich variety of scientific
disciplines including microbiome studies
\citep{xu2015assessment,hu2018zero,metwally2018review,aldirawi2023univariate},
insurance \citep{lambert1992zero,lee2002modeling,yip2005modeling}, health
care \citep{paliwal2017chronic,gilles2017distribution,mouatassim2012poisson},
transportation safety \citep{chen2018bicycle}, and ecology
\citep{sileshi2009traditional}. Sparse data are often strongly skewed and
overdispersed, and their frequency of zeros may substantially exceed that
predicted by a standard Poisson or negative binomial regression model.
Ordinary count regression can therefore provide inadequate fit and misleading
inference.

Two widely used approaches address this problem. Hurdle models separate the
probability of a zero from the zero-truncated distribution of positive
outcomes \citep{mullahy1986specification,heilbron1994zero}. Zero-inflated
models instead represent the data as a mixture of a structural-zero component
and a baseline distribution that may itself generate zeros. 
The zero-inflated Poisson model proposed by \citet{lambert1992zero} is the
best-known example. When the nonstructural count component exhibits
overdispersion, the Poisson distribution can be replaced by a negative
binomial distribution, resulting in the zero-inflated negative binomial
model \citep{ridout2001score,cheung2002zero,lewsey2004utility}. Other
extensions include zero-inflated binomial models \citep{hall2000zero},
two-part log-normal and zero-inflated gamma models
\citep{duan1983comparison,mills2013adjusting}, and zero-or-one-inflated
beta regression \citep{ospina2012general}.

Most existing formulations are developed separately for a particular
baseline distribution, and parameters other than the zero-modification
probability and the conditional mean are often treated as fixed. This can be
restrictive when dispersion or shape changes with the covariates. For
example, a negative binomial model with constant dispersion cannot represent
covariate-dependent heterogeneity in the conditional variance. Likewise,
holding the shape parameters of a beta-binomial or beta-negative-binomial
distribution fixed may obscure changes in the distribution that are not
captured by the mean alone. A general treatment of these models is also
useful for likelihood-based inference, since deriving the Fisher information
separately for every baseline distribution is cumbersome.

\cite{yee2015vector} described a larger and more flexible statistical framework to extend GLMs, called vector generalized linear models (VGLMs) and vector generalized additive models (VGAMs).
VGLM is based on assigning a link function $g_i$ for each parameter $\theta_i$, where the parameter $\theta_i$ is a linear combination of the explanatory variables.
\begin{equation}\label{equ:vglm}
g_{i}\left(\theta_{i}\right)=\eta_{i}=\boldsymbol{\beta}_{i}^{T} \boldsymbol{x}=\beta_{(i) 1} x_{1}+\cdots+\beta_{(i) p} x_{p}, \quad i=1, \ldots, b
\end{equation}
VGAMs is an extension of~\eqref{equ:vglm}. That is,
\begin{equation}
g_{i}\left(\theta_{i}\right)=\eta_{i}=\sum_{k=1}^{d} f_{(i) k}\left(x_{k}\right), \quad i=1, \ldots, b
\end{equation}
where $f_{(i) k}$ is a smooth function.

The models discussed in this paper, including Hurdle Regression Models (HRM), and Zero-inflated Regression Models (ZIRM), are more general than VGLM but more specific than VGAM. More specifically, we link the model parameters with covariate matrices as follows:
\begin{eqnarray}
 g(\phi_i) &=& {\mathbf G}_i^T \boldsymbol\gamma\label{equ:ZIRMequ}\\
h_j(\theta_{ij}) &=& {\mathbf B}_{ij}^T {\boldsymbol\beta}_j\label{equ:ZIRMequ2}
\end{eqnarray}
where $g$ and $h_1,$ $\ldots,$ $h_b$ are given link functions. $\boldsymbol\gamma, {\boldsymbol\beta}_1, \ldots, {\boldsymbol\beta}_b$ are regression coefficients, ${\mathbf G}_i = (r_1({\mathbf x}_i), \ldots, r_s({\mathbf x}_i))^T \in \mathbb{R}^s$  and ${\mathbf B}_{ij} = (q_{j1}({\mathbf x}_i), \ldots, q_{jt_j}({\mathbf x}_i))^T $ $\in \mathbb{R}^{t_j}$  are the corresponding predictors, $r_i$'s and $q_{ji}$'s are known functions. Examples include  ${\mathbf G}_i = {\mathbf B}_{ij} = (1, x_{i1}, \ldots, x_{id})^T$ for main-effects model and ${\mathbf G}_i = {\mathbf B}_{ij} = (1, x_{i1}, \ldots, x_{id}, x_{i1}x_{i2}, \ldots,$ $x_{i,d-1} x_{id})^T$ for model with both main effects and order-2 interactions. We will review and discuss our approach with more details in Sections~\ref{sec:H.models} and~\ref{sec:ZImodels}.

The zero-inflated regression models (ZIRM) considered here provide a general framework that includes several existing zero-inflated models, such as ZIP, ZINB with fixed 
 $r$, and ZIBB with constant prior parameters. It also includes new models for discrete and continuous distributions, such as ZINB with flexible $r$, ZIBB with flexible prior parameters, and ZIBNB. The corresponding Hurdle Regression Models (HRM) can also be used for zero-altered responses. Having these models in one framework makes it easier to select an appropriate model for a given dataset using model selection criteria such as AIC and BIC. Although ZIRM and Hurdle models are special classes of models available in VGAM, we derive the Fisher information matrix for these models. The numerical examples illustrate how Fisher-information-based intervals compare with percentile bootstrap intervals in two fitted models.

The remainder of the paper is organized as follows. Sections~\ref{sec:H.models}
and~\ref{sec:ZImodels} develop the hurdle and zero-inflated regression
frameworks, respectively. Section~\ref{sec:zicrm} considers zero-inflated
continuous responses, and Section~\ref{sec:asymptotic_properties} presents the asymptotic
results. Section~\ref{sec:simulation_study} compares Fisher-information and
bootstrap confidence intervals. Section~\ref{sec:application} presents the
two data applications, and Section~\ref{sec:conclusion} concludes. Technical
proofs, additional examples, and complete model-comparison tables are
provided in the Supplementary Material.


\section{Hurdle Regression Models}~\label{sec:H.models}

In this section, we construct a fairly general class of zero-altered or hurdle regression models (ZARM or HRM) for independent observations $(Y_i, {\mathbf x}_i)$, $i=1, \ldots, n$, where $Y_i$ is a univariate response following a zero-altered probabilistic model (see, for example, \cite{metwally2018review}, for a good review)
\begin{equation}\label{eq:ZA_prob_model}
f_{\rm ZA}(y| \phi_i, {\boldsymbol\theta}_i) = \phi_i\cdot  {\mathbf 1}_{\{y=0\}} + \frac{1-\phi_i}{1-p_0(\boldsymbol\theta_i)} f_{\boldsymbol\theta_i}(y) \cdot {\mathbf 1}_{\{y\neq 0\}}
\end{equation}
with parameters $\phi_i \in [0,1], {\boldsymbol\theta}_i = (\theta_{i1}, \ldots, \theta_{ib})^T \in \mathbb{R}^b$, baseline distribution function $f_{\boldsymbol\theta_i}(y)$, and covariates ${\mathbf x}_i = (x_{i1}, \ldots, x_{id})^T \in \mathbb{R}^d$, where $p_0(\boldsymbol\theta_i) = P_{\boldsymbol\theta_i}(Y'_i=0)$ if $Y'$ follows the baseline distribution. A special case is when $p_0(\boldsymbol\theta_i)=0$, $f_{\rm ZA}(y| \phi_i, {\boldsymbol\theta}_i) = \phi_i\cdot  {\mathbf 1}_{\{y=0\}} + (1-\phi_i) f_{\boldsymbol\theta_i}(y) \cdot {\mathbf 1}_{\{y\neq 0\}}$. A continuous  baseline distribution is such an example.

The zero-altered or hurdle regression model considered here assumes the existence of link functions $g$ and $h_1,$ $\ldots,$ $h_b$ such that
\begin{equation}\label{eq:ZARM}
\left\{\begin{array}{ll}
g(\phi_i) = {\mathbf G}_i^T \boldsymbol\gamma\ , & i=1, \ldots, n\\
h_j(\theta_{ij}) = {\mathbf B}_{ij}^T {\boldsymbol\beta}_j\ , & i=1, \ldots, n;\ j=1, \ldots, b
\end{array}
\right.
\end{equation}
where $\boldsymbol\gamma, {\boldsymbol\beta}_1, \ldots, {\boldsymbol\beta}_b$ are regression coefficients, ${\mathbf G}_i = (r_1({\mathbf x}_i), \ldots, r_s({\mathbf x}_i))^T \in \mathbb{R}^s$  and ${\mathbf B}_{ij} = (q_{j1}({\mathbf x}_i), \ldots, q_{jt_j}({\mathbf x}_i))^T \in \mathbb{R}^{t_j}$  are the corresponding predictors, where $r_i$'s and $q_{ji}$'s are known functions. Examples include  ${\mathbf G}_i = {\mathbf B}_{ij} = (1, x_{i1}, \ldots, x_{id})^T$ for main-effects models and ${\mathbf G}_i = {\mathbf B}_{ij} = (1, x_{i1}, \ldots, x_{id}, $ $x_{i1}x_{i2}, \ldots,$ $x_{i,d-1} x_{id})^T$ for models with both main effects and order-2 interactions. For example, 
\cite{saffari2012hurdle} used hurdle negative binomial regression model  (with main-effects) for fitting right censored data.

\begin{remark}\label{remark:unknown_constant}{\rm
A special case of model~\eqref{eq:ZARM} is $\theta_{ij}\equiv \theta_j$ for all $i$. For example, the parameter $r$, the number of failures, in a negative binomial regression model is often to be assumed to be an unknown constant for all observations (see, for example, \cite{raihan2019estimation}). In this case, no matter what the link function $h_j$ is, ${\mathbf B}_{ij}^T \boldsymbol\beta_j$ is a constant for all $i$ as well. For simplicity, we let in this case $h_j(\theta)\equiv \theta$, that is, the identity function, ${\mathbf B}_{ij}=1 \in \mathbb{R}$, $t_j=1$ and $\boldsymbol\beta_j = \beta_j \in \mathbb{R}$.
}\end{remark}


\subsection{Maximum likelihood estimate for hurdle regression models}~\label{sec::hurdle_mle}

Throughout this paper we assume that the link functions $g, h_1, \ldots, h_b$ are one-to-one and differentiable, which holds for commonly used link functions in the literature. Then we have $\phi_i = g^{-1}({\mathbf G}_i^T \boldsymbol\gamma)$, $\theta_{ij} = h_j^{-1}({\mathbf B}_{ij}^T \boldsymbol\beta_j)$, and the likelihood function for the regression coefficients 
\begin{equation}\label{eq:hurdle_regression_L}
L(\boldsymbol\gamma, \boldsymbol\beta_1, \ldots, \boldsymbol\beta_b) = \prod_{i:y_i=0} \phi_i \cdot \prod_{i:y_i\neq 0} (1-\phi_i) \cdot \prod_{i:y_i\neq 0} \frac{f_{{\boldsymbol\theta}_i}(y_i)}{1-p_0({\boldsymbol\theta}_i)}
\end{equation}
Since $\boldsymbol\gamma$, or equivalently $\phi_i$'s, is separable from $\boldsymbol\beta_1, \ldots, \boldsymbol\beta_b$ in \eqref{eq:hurdle_regression_L}, the maximum likelihood estimate (MLE) of $\boldsymbol\gamma$ can be obtained by fitting a generalized linear model (GLM) with responses ${\mathbf 1}_{Y_i = 0}$'s.

\begin{theorem}\label{thm:hurdle_regression_mle}
The MLEs for the coefficients of hurdle regression model~\eqref{eq:ZARM} can be obtained as follows:
\begin{itemize}
\item[(1)] By fitting a GLM with binary response $z_i = {\mathbf 1}_{y_i=0}$, predictors ${\mathbf G}_i$ and link function $g$, we obtain the MLE  $\hat{\boldsymbol\gamma}$.
\item[(2)] By fitting the zero-truncated regression model on the nonzero observations, we obtain the MLEs $\hat{\boldsymbol\beta_1}, \ldots, \hat{\boldsymbol\beta}_b$ that maximize $\prod_{i:y_i\neq 0} f_{{\boldsymbol\theta}_i}(y_i)/[1-p_0({\boldsymbol\theta}_i)]$.
\end{itemize}
\end{theorem}

In order to find the MLEs for ${\boldsymbol\beta}_j$'s more efficiently, we need the first-order derivatives of the log-likelihood of the zero-truncated regression model:
\[
l_{\rm tr}(\boldsymbol\beta_1, \ldots, \boldsymbol\beta_b) =  \sum_{i:y_i\neq 0} \log f_{{\boldsymbol\theta}_i}(y_i) -\ \sum_{i:y_i\neq 0} \log[1-p_0({\boldsymbol\theta}_i)]
\]
For $j=1, \ldots, b$, the required formulas are
\[
\frac{\partial l_{\rm tr}}{\partial \boldsymbol\beta_j} = 
\sum_{i:y_i\neq 0} \left[ \frac{\partial \log f_{{\boldsymbol\theta}_i}(y_i)}{\partial \theta_{ij}} + \frac{p_0({\boldsymbol\theta}_i)}{1-p_0({\boldsymbol\theta}_i)} \cdot \frac{\partial \log p_0({\boldsymbol\theta}_i)}{\partial \theta_{ij}} \right] (h_j^{-1})'({\mathbf B}_{ij}^T \boldsymbol\beta_j) {\mathbf B}_{ij}
\]
That is, once given $f_{\boldsymbol\theta_i}(y)$, we  only need to calculate $\partial \log f_{{\boldsymbol\theta}_i}(y_i)/\partial \theta_{ij}$ and $\partial \log p_0({\boldsymbol\theta}_i)/\partial \theta_{ij}$.

The proof of Theorem\ref{thm:hurdle_regression_mle}, as well as other proofs, is relegated to Section~\ref{sec:proofs} of the Supplementary Material.

\begin{example}\label{ex:HBNB}{\rm 
{\bf Beta Negative Binomial Hurdle (BNBH) Regression Model}\quad
Beta negative binomial hurdle (BNBH) was identified by \cite{aldirawi2019identifying} as the most flexible probabilistic model for a microbiome data. In a BNBH model, the baseline distribution is the beta-negative binomial distribution with the pmf
\[
f_{{\boldsymbol\theta}_i}(y_i) = \dbinom{r_i+y_i-1}{y_i} \frac{{\rm Beta}(r_i + \alpha_i,  y_i + \beta_i)}{{\rm Beta}(\alpha_i,\beta_i)}
\]

at $y_i=0, 1, \ldots$ with $\boldsymbol\theta_i = (r_i, \alpha_i, \beta_i)^T$. 

For regression purposes, we need 
$$p_0(\boldsymbol\theta_i) =\frac{\Gamma(r_i + \alpha_i) \Gamma(\alpha_i+\beta_i)}{\Gamma(r_i + \alpha_i + \beta_i) \Gamma(\alpha_i)}$$

\begin{eqnarray*}
\frac{\partial\log f_{\boldsymbol\theta_i}(y_i)}{\partial r_i} &=& \Psi(r_i + y_i) - \Psi(r_i) + \Psi(r_i + \alpha_i) - \Psi(r_i+y_i+\alpha_i+\beta_i)\\
\frac{\partial\log f_{\boldsymbol\theta_i}(y_i)}{\partial \alpha_i} &=& \Psi(r_i+\alpha_i) - \Psi(r_i+y_i+\alpha_i+\beta_i) + \Psi(\alpha_i+\beta_i) - \Psi(\alpha_i)\\
\frac{\partial\log f_{\boldsymbol\theta_i}(y_i)}{\partial \beta_i} &=& \Psi(y_i+\beta_i) - \Psi(r_i+y_i+\alpha_i+\beta_i) +  \Psi(\alpha_i+\beta_i) - \Psi(\beta_i) \\
\frac{\partial \log p_0(\boldsymbol\theta_i)}{\partial r_i} &=& \Psi(r_i+\alpha_i) - \Psi(r_i+\alpha_i+\beta_i) \\
\frac{\partial \log p_0(\boldsymbol\theta_i)}{\partial \alpha_i} &=& \Psi(r_i+\alpha_i) + \Psi(\alpha_i+\beta_i) - \Psi(r_i+\alpha_i+\beta_i) - \Psi(\alpha_i) \\
\frac{\partial\log p_0(\boldsymbol\theta_i)}{\partial \beta_i} &=& \Psi(\alpha_i+\beta_i) - \Psi(r_i+\alpha_i+\beta_i)
\end{eqnarray*}
where $\Psi(\cdot) = \Gamma'(\cdot)/\Gamma(\cdot)$ is known as the {\it digamma} function. If we define the link functions $h_1 = h_2 = h_3 = \log$, then $(h_j^{-1})' = \exp$.
}\hfill{$\Box$}
\end{example}

\subsection{Fisher information matrix for hurdle regression models}~\label{sec::hurdle_fisher}

Let $\boldsymbol\pi = (\boldsymbol\gamma^T, \boldsymbol\beta_1^T, \ldots, \boldsymbol\beta_b^T)^T \in \mathbb{R}^{p}$ be the vector of regression coefficients, where $p = s + t_1 + \cdots + t_b$~. Then the log-likelihood function is
\begin{eqnarray*}
l(\boldsymbol\pi)
&=& \sum_{i=1}^n \log (\phi_i) {\mathbf 1}_{\{Y_i= 0\}}+\sum_{i=1}^n \log (1-\phi_i) {\mathbf 1}_{\{Y_i\neq 0\}} \\
& & +\ \sum_{i=1}^n \log f_{\boldsymbol\theta_i}(Y_i) {\mathbf 1}_{\{Y_i\neq 0\}}-\sum_{i=1}^n\log \left[1- p_0({\boldsymbol\theta}_i)\right] {\mathbf 1}_{\{Y_i\neq 0\}}
\end{eqnarray*}
Then $\partial l/\partial \boldsymbol\pi = (\partial l/\partial \boldsymbol\gamma^T, \partial l/\partial \boldsymbol\beta_1^T, \ldots, \partial l/\partial \boldsymbol\beta_b^T)^T$. 

\begin{lemma}\label{lem:hurdle_dl_dpi}
For hurdle regression model~\eqref{eq:ZA_prob_model} associated with~\eqref{eq:ZARM},
\[
E\left(\frac{\partial l}{\partial \boldsymbol\beta_j}\right) = \sum_{i=1}^n (h_j^{-1})'({\mathbf B}_{ij}^T\boldsymbol\beta_j) {\mathbf B}_{ij} \frac{1-\phi_i}{1-p_0({\boldsymbol\theta}_i)} E\left[\frac{\partial \log f_{\boldsymbol\theta_i}(Y_i')}{\partial \theta_{ij}}\right],
\]
 and $E(\partial l/\partial \boldsymbol\gamma)= 0$, where $Y_i' \sim f_{\boldsymbol\theta_i}(y)$, a baseline distribution.
\end{lemma}

Under regularity conditions (see, for example, Chapter~18 in \cite{ferguson1996}), the baseline distribution satisfies $E\left[\partial \log f_{\boldsymbol\theta_i}(Y_i')/\partial \theta_{ij}\right] = 0$ and thus $E\left(\partial l/\partial \boldsymbol\beta_j\right) =0$ as well. Then the Fisher information matrix
\begin{equation}\label{eq:fisher}
{\mathbf F}(\boldsymbol\pi) 
= E \left(\frac{\partial l}{\partial \boldsymbol{\pi}} \cdot \frac{\partial l}{\partial \boldsymbol{\pi}^{T}}\right) = E\left[
\begin{array}{cccc}
\frac{\partial l}{\partial \boldsymbol{\gamma}} \frac{\partial l}{\partial \boldsymbol{\gamma}^T} & \frac{\partial l}{\partial \boldsymbol{\gamma}}  \frac{\partial l}{\partial \boldsymbol{\beta}_1^T} & \cdots & \frac{\partial l}{\partial \boldsymbol{\gamma}}  \frac{\partial l}{\partial \boldsymbol{\beta}_b^T}\\
\frac{\partial l}{\partial \boldsymbol{\beta}_1}  \frac{\partial l}{\partial \boldsymbol{\gamma}^T}
& \frac{\partial l}{\partial \boldsymbol{\beta}_1}  \frac{\partial l}{\partial \boldsymbol{\beta}_1^T} & \cdots & \frac{\partial l}{\partial \boldsymbol{\beta}_1}  \frac{\partial l}{\partial \boldsymbol{\beta}_b^T}\\
\vdots & \vdots & \vdots & \vdots \\
\frac{\partial l}{\partial \boldsymbol{\beta}_b}  \frac{\partial l}{\partial \boldsymbol{\gamma}^T}
& \frac{\partial l}{\partial \boldsymbol{\beta}_b}  \frac{\partial l}{\partial \boldsymbol{\beta}_1^T} & \cdots & \frac{\partial l}{\partial \boldsymbol{\beta}_b}  \frac{\partial l}{\partial \boldsymbol{\beta}_b^T}
\end{array}\right]
\end{equation}

\begin{theorem}\label{thm:fisher.h}
If the baseline distribution satisfies $E\left[\partial \log f_{\boldsymbol\theta_i}(Y_i')/\partial \theta_{ij}\right] = 0$ for all $i$ and $j$, then the Fisher information matrix~\eqref{eq:fisher} of the hurdle regression model~\eqref{eq:ZA_prob_model}$+$\eqref{eq:ZARM} is given by $
E\left(\frac{\partial l}{\partial \boldsymbol{\gamma}}  \frac{\partial l}{\partial \boldsymbol{\gamma}^T}\right)$ $= \sum_{i=1}^n  \frac{1}{\phi_i(1-\phi_i)}  {\mathbf H}_i {\mathbf H}_i^T$, $E\left(\frac{\partial l}{\partial \boldsymbol{\gamma}}  \frac{\partial l}{\partial\boldsymbol{\beta}_j^T}\right) = 0$, and
\begin{eqnarray*}
E\left(\frac{\partial l}{\partial {\boldsymbol\beta}_s} \cdot \frac{\partial l}{\partial {\boldsymbol\beta}_t^T}\right) &=& \sum_{i=1}^n  \frac{1-\phi_i}{1-p_0({\boldsymbol\theta}_i)}\left(E\left[ \frac{\partial \log f_{\boldsymbol\theta_i}(Y_i')}{\partial \theta_{is}} \cdot \frac{\partial \log f_{\boldsymbol\theta_i}(Y_i')}{\partial \theta_{it}} \right] \right.\\
&-& \left. \frac{p_0({\boldsymbol\theta}_i)}{1-p_0({\boldsymbol\theta}_i)} \frac{\partial \log p_0({\boldsymbol\theta}_i)}{\partial \theta_{is}} \frac{\partial \log p_0({\boldsymbol\theta}_i)}{\partial \theta_{it}}\right) {\mathbf C}_{is} {\mathbf C}_{it}^T 
\end{eqnarray*}	
where ${\mathbf H}_i = (g^{-1})'({\mathbf G}_i^T \boldsymbol\gamma) {\mathbf G}_i  \in \mathbb{R}^s$, ${\mathbf C}_{ij} = (h_j^{-1})'({\mathbf B}_{ij}^T {\boldsymbol\beta}_j) {\mathbf B}_{ij}  \in \mathbb{R}^{t_j}$, and $Y_i' \sim f_{{\boldsymbol\theta}_i}(y)$, the baseline distribution.
\end{theorem}

For special cases when $\theta_{ij}\equiv \theta_j$ for some $j$ and all $i$ (see Remark~\ref{remark:unknown_constant}), $h_j$ is the identify function, ${\mathbf B}_{ij}=1$ and $\boldsymbol\beta_j = \beta_j \in \mathbb{R}$. For such a $j$, $(h_j^{-1})'(\eta)\equiv 1$,  ${\mathbf C}_{ij}=1 \in \mathbb{R}$, and Theorem~\ref{thm:fisher.h} still holds.

\begin{example}\label{ex:zap_logit} {\bf Poisson Hurdle (PH) with logit link}\quad {\rm
A zero-altered Poisson (ZAP) or Poisson hurdle (PH) regression model was described by \cite{min2005}. In our notations, the baseline distribution is Poisson$(\theta_i)$ (that is, $b=1$ and ${\boldsymbol\theta}_i = \theta_i = h^{-1}({\mathbf B}_i^T \boldsymbol\beta)$ with index $j$ omitted) with pmf $f_{\theta_i}(y)= e^{-\theta_i}\theta_i^{y}/y!$ and $p_0(\theta_i) = e^{-\theta_i}$. Then $\partial \log f_{\theta_i}(y)/\partial \theta_i = y/\theta_i -1$ and $\partial \log p_0(\theta_i)/\partial \theta_i = -1$. If $Y_i' \sim f_{\theta_i}(y)$, then 
\[
E\left(\frac{\partial \log f_{\theta_i} (Y_i')}{\partial \theta_i}\right) = \frac{E(Y_i')}{\theta_i} - 1 = 0,\>
E\left(\frac{\partial \log f_{\theta_i} (Y_i')}{\partial \theta_i}\cdot \frac{\partial \log f_{\theta_i} (Y_i')}{\partial \theta_i}\right) = \frac{1}{\theta_i}
\]
In \cite{min2005}, logit link $g(\phi_i) = \log(\phi_i/(1-\phi_i)) = {\mathbf G}_i^T \boldsymbol\gamma$ and log link $h(\theta_i) = \log(\theta_i) = {\mathbf B}_i^T \boldsymbol\beta$ were used. Then ${\mathbf H}_i = (g^{-1})'({\mathbf G}_i^T \boldsymbol\gamma) {\mathbf G}_i = \phi_i (1-\phi_i) {\mathbf G}_i$ and ${\mathbf C}_{i} = (h^{-1})'({\mathbf B}_i^T \boldsymbol\beta) {\mathbf B}_i = \theta_i {\mathbf B}_i$ in this case. According to Theorem~\ref{thm:fisher.h}, the Fisher information matrix for this regression model is given by $E\left(\frac{\partial l}{\partial \boldsymbol{\gamma}}  \frac{\partial l}{\partial \boldsymbol{\gamma}^{T}}\right) =
\sum_{i=1}^n  \phi_i (1-\phi_i) {\mathbf G}_i {\mathbf G}_i^T$, $E\left(\frac{\partial l}{\partial \boldsymbol{\gamma}} \frac{\partial l}{\partial \boldsymbol{\beta}^{T}}\right) = 0$, and $E\left(\frac{\partial l}{\partial {\boldsymbol\beta}} \frac{\partial l}{\partial {\boldsymbol\beta}^{T}}\right) = \sum_{i=1}^n \frac{(1-\phi_i) \theta_i (1-e^{-\theta_i} - \theta_i e^{-\theta_i})}{(1-e^{-\theta_i})^2} {\mathbf B}_{i} {\mathbf B}_{i}^T$.
\hfill{$\Box$}
}\end{example}

Another example of Poisson hurdle with loglog link function (Example~\ref{ex:zap_loglog}) is relegated to Section~\ref{sec:examples} of the Supplementary Material.

\section{Zero-inflated Regression Models}~\label{sec:ZImodels}

In this section, we consider a general class of zero-inflated regression models (ZIRM) for independent observations $(Y_i, {\mathbf x}_i)$, $i=1, \ldots, n$, where $Y_i$ is a univariate response following a zero-inflated probabilistic model (see \cite{metwally2018review} for a good review)
\begin{equation}\label{eq:zi_prob_model}
f_{\rm ZI}(y| \phi_i, {\boldsymbol\theta}_i) = \left[\phi_i + (1-\phi_i) p_0({\boldsymbol\theta}_i)\right]\cdot  {\mathbf 1}_{\{y=0\}} + (1-\phi_i) f_{{\boldsymbol\theta}_i}(y) \cdot {\mathbf 1}_{\{y\neq 0\}}
\end{equation}
with parameters $\phi_i \in [0,1], {\boldsymbol\theta}_i = (\theta_{i1}, \ldots, \theta_{ib})^T \in \mathbb{R}^b$, baseline distribution function $f_{\boldsymbol\theta_i}(y)$,  and covariates ${\mathbf x}_i = (x_{i1}, \ldots, x_{id})^T$. An interesting fact is that if $p_0({\boldsymbol\theta}_i)=0$, then  $f_{\rm ZI}(y| \phi_i, {\boldsymbol\theta}_i)$ $= f_{\rm ZA}(y| \phi_i, {\boldsymbol\theta}_i)$. For example, if the baseline distribution is continuous, zero-inflated models and the corresponding zero-altered models are essentially the same.

Similar as \eqref{eq:ZARM} in zero-altered or hurdle regression models, we consider a general class of zero-inflated regression models with link functions $g$ and $h_1,$ $\ldots,$ $h_b$ such that $\phi_i = g^{-1}({\mathbf G}_i^T \boldsymbol\gamma)$ and $\theta_{ij} = h_j^{-1}({\mathbf B}_{ij}^T {\boldsymbol\beta}_j)$, $i=1, \ldots, n; j=1, \ldots, b$, with regression coefficients $\boldsymbol\gamma \in \mathbb{R}^s, {\boldsymbol\beta}_1 \in \mathbb{R}^{t_1}, \ldots, {\boldsymbol\beta}_b \in \mathbb{R}^{t_b}$. 


\subsection{Maximum likelihood estimate for ZIRM}\label{sec::mle_zirm}

Same as in hurdle regression models, we denote $\boldsymbol\pi = (\boldsymbol\gamma^T, \boldsymbol\beta_1^T, \ldots, \boldsymbol\beta_b^T)^T \in \mathbb{R}^{p}$ as the vector of regression coefficients. The likelihood and log-likelihood functions for the regression coefficients are 
\begin{eqnarray*}
L(\boldsymbol\pi) &=& \prod_{i:y_i=0} [\phi_i + (1-\phi_i) p_0({\boldsymbol\theta}_i)] \cdot \prod_{i:y_i\neq 0} (1-\phi_i) f_{\boldsymbol\theta_i}(y_i) 
 \\
l(\boldsymbol\pi) &=& \sum_{i:y_i=0} \log [\phi_i + (1-\phi_i) p_0({\boldsymbol\theta}_i)]
+ \sum_{i:y_i\neq 0} \log (1-\phi_i) + \sum_{i:y_i\neq 0} \log f_{\boldsymbol\theta_i}(y_i)
\end{eqnarray*}

In order to obtain the maximum likelihood estimates that maximize the likelihood function, we need the following first-order derivatives
\begin{eqnarray*}
\frac{\partial l}{\partial \boldsymbol\gamma} &=& 
-\sum_{i:y_i\neq 0} \frac{(g^{-1})'({\mathbf G}_i^T \boldsymbol\gamma)}{1-\phi_i} {\mathbf G}_i + \sum_{i:y_i=0} \frac{[1-p_0({\boldsymbol\theta}_i)] (g^{-1})'({\mathbf G}_i^T \boldsymbol\gamma)}{\phi_i + (1-\phi_i) p_0({\boldsymbol\theta}_i)} {\mathbf G}_i
\\
\frac{\partial l}{\partial \boldsymbol\beta_j} &=& 
\sum_{i:y_i\neq 0} \frac{\partial \log f_{\boldsymbol\theta_i}(y_i)}{\partial \theta_{ij}} \cdot (h_j^{-1})'({\mathbf B}_{ij}^T\boldsymbol\beta_j) {\mathbf B}_{ij}\\
& &+\ \sum_{i:y_i=0} \frac{(1-\phi_i) p_0({\boldsymbol\theta}_i)}{\phi_i + (1-\phi_i) p_0({\boldsymbol\theta}_i)} \cdot \frac{\partial \log p_0({\boldsymbol\theta}_i)}{\partial \theta_{ij}} \cdot  (h_j^{-1})'({\mathbf B}_{ij}^T \boldsymbol\beta_j) {\mathbf B}_{ij}
\end{eqnarray*}
Thus only $\partial \log f_{{\boldsymbol\theta}_i}(y_i)/\partial \theta_{ij}$ and $\partial \log p_0({\boldsymbol\theta}_i)/\partial \theta_{ij}$ are needed for different baseline distributions.

To find the MLE numerically, we recommend the Fisher scoring method (see, for example, section~4.6.2 in \cite{agresti2013} for a description), which requires the above first-order derivatives, as well as the Fisher information matrix provided below.

\subsection{Fisher information matrix for ZIRM} \label{sec::fisher_zi}

\begin{lemma}\label{lem:zirm_dl_dpi}
For zero-inflated regression model~\eqref{eq:zi_prob_model} associated with~\eqref{eq:ZARM},
\[
E\left(\frac{\partial l}{\partial \boldsymbol\beta_j}\right) = \sum_{i=1}^n (h_j^{-1})'({\mathbf B}_{ij}^T\boldsymbol\beta_j) {\mathbf B}_{ij} (1-\phi_i) E\left[\frac{\partial \log f_{\boldsymbol\theta_i}(Y_i')}{\partial \theta_{ij}}\right],
\]

and  $E(\partial l/\partial \boldsymbol\gamma) = 0$, 
where $Y_i' \sim f_{\boldsymbol\theta_i}(y)$, a baseline distribution.
\end{lemma}

Under regularity conditions, the baseline distribution satisfies $E\left(\partial l/\partial \boldsymbol\beta_j\right)$ $=0$ and $E\left[\partial \log f_{\boldsymbol\theta_i}(Y_i')/\partial \theta_{ij}\right] = 0$. The Fisher information matrix of ZIRM also takes the form of \eqref{eq:fisher}.

\begin{theorem}\label{thm:fisher}
If the baseline distribution satisfies $E\left[\partial \log f_{\boldsymbol\theta_i}(Y_i')/\partial \theta_{ij}\right] = 0$ for all $i$ and $j$, then the Fisher information matrix~\eqref{eq:fisher} of the zero-inflated regression model~\eqref{eq:zi_prob_model}$+$\eqref{eq:ZARM} is given by 
\begin{eqnarray*}
E\left(\frac{\partial l}{\partial \boldsymbol{\gamma}} \cdot \frac{\partial l}{\partial \boldsymbol{\gamma}^{T}}\right) 
&=&
\sum_{i=1}^n  \frac{1 - p_0({\boldsymbol\theta}_i)}{(1-\phi_i)\left[\phi_i + (1-\phi_i) p_0({\boldsymbol\theta}_i)\right]}   {\mathbf H}_i {\mathbf H}_i^T\\
E\left(\frac{\partial l}{\partial \boldsymbol{\gamma}} \cdot \frac{\partial l}{\partial \boldsymbol{\beta_l}^{T}}\right)
&=& 
\sum_{i=1}^n \frac{p_0({\boldsymbol\theta}_i)}{\phi_i + (1-\phi_i) p_0({\boldsymbol\theta}_i)} \cdot \frac{\partial \log p_0({\boldsymbol\theta}_i)}{\partial \theta_{il}} {\mathbf H}_{i} {\mathbf C}_{il}^{T}\\
E\left(\frac{\partial l}{\partial {\boldsymbol\beta}_s} \cdot \frac{\partial l}{\partial {\boldsymbol\beta}_t^{T}}\right) &=& \sum_{i=1}^n (1-\phi_i) \left( E\left[ \frac{\partial \log f_{\boldsymbol\theta_i}(Y_i')}{\partial \theta_{is}} \cdot \frac{\partial \log f_{\boldsymbol\theta_i}(Y_i')}{\partial \theta_{it}} \right] \right.\\
&-& \left. \frac{\phi_i  p_0({\boldsymbol\theta}_i)}{\phi_i + (1-\phi_i) p_0({\boldsymbol\theta}_i)} \cdot \frac{\partial \log p_0({\boldsymbol\theta}_i)}{\partial \theta_{is}} \cdot \frac{\partial \log p_0({\boldsymbol\theta}_i)}{\partial \theta_{it}}\right) {\mathbf C}_{is} {\mathbf C}_{it}^T
\end{eqnarray*}	
where ${\mathbf H}_i = (g^{-1})'({\mathbf G}_i^T \boldsymbol\gamma) {\mathbf G}_i  \in \mathbb{R}^s$, ${\mathbf C}_{ij} = (h_j^{-1})'({\mathbf B}_{ij}^T {\boldsymbol\beta}_j) {\mathbf B}_{ij}  \in \mathbb{R}^{t_j}$, and $Y_i' \sim f_{{\boldsymbol\theta}_i}(y)$, the baseline distribution.
\end{theorem}

\begin{example}\label{ex:ZINBregression}{\bf ZINB with flexible $r$}\quad{\rm
In this paper, we introduce a different ZINB regression model which links the parameter $r$ with covariates as well and fits the insurance claim data (see ~\ref{sec:insurance}) better. In this model, the baseline distributions are negative binomial with parameters $\boldsymbol\theta_i = (r_i, p_i)$ and pmf $f_{\boldsymbol\theta_i}(y)= \frac{\Gamma(y+r_i)}{\Gamma(y+1) \Gamma(r_i)} p_i^{y}(1-p_i)^{r_i}$, $y \in \{0, 1, 2, \ldots\}$. Then 
$p_0(\boldsymbol\theta_i) = (1-p_i)^{r_i}$, $\partial\log p_0(\boldsymbol\theta_i)/\partial r_i = \log (1-p_i)$ and $\partial \log p_0(\boldsymbol\theta_i)/\partial p_i = -r_i/(1-p_i)$. According to Example~3 in \cite{aldirawi2021modeling}, $E\left(\partial\log f_{\boldsymbol\theta_i}(Y_i')/\partial p_i\right) = 0$ and $E\left(\partial\log f_{\boldsymbol\theta_i}(Y_i')/\partial r_i\right) = E\Psi(Y_i'+r_i)-\Psi(r_i)+\log(1-p_i) = 0$ if $Y_i' \sim f_{\boldsymbol\theta_i}(y)$, where $\Psi(\cdot) = \Gamma'(\cdot)/\Gamma(\cdot)$ is known as the {\it digamma} function.

According to Lemma~\ref{lemma:digamma} (see also Example~3 in \cite{aldirawi2021modeling}), if $Y_i' \sim { NB}(r_i, p_i)$, then
\begin{eqnarray*}
E\left[\frac{\partial \log f_{\boldsymbol\theta_i}(Y_i')}{\partial r_i}\cdot \frac{\partial \log f_{\boldsymbol\theta_i}(Y_i')}{\partial r_i}\right] &=& E\left[\Psi^2(Y_i'  + r_i)\right] - \left[\log(1-p_i) - \Psi(r_i)\right]^2\\
E\left[\frac{\partial \log f_{\boldsymbol\theta_i}(Y_i')}{\partial r_i}\cdot \frac{\partial \log f_{\boldsymbol\theta_i}(Y_i')}{\partial p_i}\right] &=& \frac{1}{1-p_i}\\
E\left[\frac{\partial \log f_{\boldsymbol\theta_i}(Y_i')}{\partial p_i}\cdot \frac{\partial \log f_{\boldsymbol\theta_i}(Y_i')}{\partial p_i}\right] &=& 
\frac{r_i}{p_i (1-p_i)^2} 
\end{eqnarray*}
Since $E\left[\Psi^2(Y_i'  + r_i)\right]$ does not have a simple form for computation, a numerical solution for estimating it may be used in practice (see, for example, \cite{guo2020numerical}).

An explicit formula of the Fisher information matrix in this case can be obtained according to Theorem~\ref{thm:fisher}. For special cases when $r_i\equiv r$ for all $i$, we have $\theta_{i1} = r$ and ${\mathbf C}_{i1} =1 \in \mathbb{R}$ for all $i$, and $\boldsymbol\beta_1 = r\in \mathbb{R}$.  
}\hfill{$\Box$}
\end{example}

More examples, including Example~\ref{ex:zip} on ZIP model with logit link, and Example~\ref{ex:ZINB_fixed_r} on ZINB model with fixed $r$ are relegated to  Section~\ref{sec:examples} in the Supplementary Material.

\section{Zero-inflated Continuous Regression Models}\label{sec:zicrm}

If the baseline distribution is continuous or discrete but with $P(Y_i'=0)=0$, then the zero-altered model~\eqref{eq:ZA_prob_model} and the zero-inflated model~\eqref{eq:zi_prob_model} are the same. We called it zero-inflated continuous (ZIC) model
\begin{equation}\label{eq:zic_prob_model}
	f_{\rm ZIC}(y| \phi_i, {\boldsymbol\theta}_i) = \phi_i\cdot  {\mathbf 1}_{\{y=0\}} + (1-\phi_i) f_{\boldsymbol\theta_i}(y) \cdot {\mathbf 1}_{\{y\neq 0\}}
\end{equation}
Note that ZIC model only assumes $p_0({\boldsymbol\theta}_i)=0$. Technically speaking, the baseline distribution does not have to be continuous. It could be discrete or mixed as long as $P(Y_i'=0)=0$ if $Y_i' \sim f_{{\boldsymbol\theta}_i}(y)$. 

We call \eqref{eq:zic_prob_model}+\eqref{eq:ZARM} the zero-inflated continuous regression model (ZICRM). As a special case of Hurdle Regression Model (HRM) and Zero-inflated Regression Model (ZIRM), we can still apply Theorem~\ref{thm:hurdle_regression_mle} for finding MLE and Lemma~\ref{lem:zirm_dl_dpi} for verifying the first-order conditions.

As a special case of Theorem~\ref{thm:fisher.h} and Theorem~\ref{thm:fisher}, we have the following theorem on the Fisher information of ZICRM:

\begin{theorem}\label{thm:fisher.zic}
	If the baseline distribution satisfies $E\left[\partial \log f_{\boldsymbol\theta_i}(Y_i')/\partial \theta_{ij}\right] = 0$ and $p_0({\boldsymbol{\theta}_i})=0$ for all $i$ and $j$, then the Fisher information matrix~\eqref{eq:fisher} of the zero-inflated continuous regression model~\eqref{eq:zic_prob_model}$+$\eqref{eq:ZARM} is given by $
	E\left(\frac{\partial l}{\partial \boldsymbol{\gamma}}  \frac{\partial l}{\partial \boldsymbol{\gamma}^T}\right)$ $= \sum_{i=1}^n  \frac{1}{\phi_i(1-\phi_i)}  {\mathbf H}_i {\mathbf H}_i^T$, $E\left(\frac{\partial l}{\partial \boldsymbol{\gamma}}  \frac{\partial l}{\partial\boldsymbol{\beta}_j^T}\right) = 0$, and
	\[
		E\left(\frac{\partial l}{\partial {\boldsymbol\beta}_s} \cdot \frac{\partial l}{\partial {\boldsymbol\beta}_t^T}\right) = \sum_{i=1}^n  (1-\phi_i) E\left[ \frac{\partial \log f_{\boldsymbol\theta_i}(Y_i')}{\partial \theta_{is}} \cdot \frac{\partial \log f_{\boldsymbol\theta_i}(Y_i')}{\partial \theta_{it}} \right] \cdot {\mathbf C}_{is} {\mathbf C}_{it}^T 
	\]
	where ${\mathbf H}_i = (g^{-1})'({\mathbf G}_i^T \boldsymbol\gamma) {\mathbf G}_i  \in \mathbb{R}^s$, ${\mathbf C}_{ij} = (h_j^{-1})'({\mathbf B}_{ij}^T {\boldsymbol\beta}_j) {\mathbf B}_{ij}  \in \mathbb{R}^{t_j}$, and $Y_i' \sim f_{{\boldsymbol\theta}_i}(y)$, the baseline distribution.
\end{theorem}

Note that the key component $E\left[ \frac{\partial \log f_{\boldsymbol\theta_i}(Y_i')}{\partial \theta_{is}} \cdot \frac{\partial \log f_{\boldsymbol\theta_i}(Y_i')}{\partial \theta_{it}} \right]$ in $E\left(\frac{\partial l}{\partial {\boldsymbol\beta}_s} \cdot \frac{\partial l}{\partial {\boldsymbol\beta}_t^T}\right)$ of Theorem~\ref{thm:fisher.zic} is actually a component of the Fisher information of the baseline distribution $f_{{\boldsymbol\theta}_i}$ at ${\mathbf x}_i$.

\begin{example}\label{ex:logistic_lognormal}{\bf Logistic-lognormal model}\quad{\rm \cite{neelon2016modeling2} described a logistic-lognormal conventional two-part model for analyzing a semicontinuous health expenditure data. In our notations, the baseline distribution is $f_{\boldsymbol\theta_i}(y) = \left(\sqrt{2\pi} \sigma y\right)^{-1} \exp\left\{-\frac{(\log y - \mu_i)^2}{2\sigma^2}\right\}$, $y>0$ with parameters $\boldsymbol\theta_i = (\mu_i, \sigma)$, where $\sigma$ is assumed to be an unknown constant. If $Y_i' \sim f_{\boldsymbol\theta_i}(y)$, then $\log Y_i' \sim N(\mu_i, \sigma^2)$. Since $\partial \log f_{\boldsymbol\theta_i}(y)/\partial\mu_i = \sigma^{-2}(\log y-\mu_i)$ and $\partial \log f_{\boldsymbol\theta_i}(y)/\partial\sigma = \sigma^{-3} (\log y-\mu_i)^2 - \sigma^{-1}$, it can be verified that $E\left[\partial \log f_{\boldsymbol\theta_i}(Y_i')/\partial\mu_i\right] = 0$ and $E\left[\partial \log f_{\boldsymbol\theta_i}(Y_i')/\partial\sigma\right] = 0$. The corresponding Fisher information matrix of $f_{\boldsymbol\theta_i}$ is ${\rm diag}\{\sigma^{-2}, 2\sigma^{-2}\}$ (see, for example, \cite{wang2020corrected}). In \cite{neelon2016modeling2}, logit link was used for $\phi_i$ and identity link was used for $\mu_i$. That is, $g(\phi_i) = \log(\phi_i/(1-\phi_i)) = {\mathbf G}_i^T \boldsymbol\gamma$ and $h_1(\mu_i) = \mu_i = {\mathbf B}_{i1}^T\boldsymbol\beta_1$. Then ${\mathbf H}_i = \phi_i (1-\phi_i) {\mathbf G}_i$, ${\mathbf C}_{i1} = {\mathbf B}_{i1}$ and ${\mathbf C}_{i2} = 1 \in \mathbb{R}$. An explicit formula of the Fisher information matrix in this case can be obtained according to Theorem~\ref{thm:fisher.zic}.
}
\end{example}

\section{Asymptotic Properties of the MLE}\label{sec:asymptotic_properties}


In Sections~\ref{sec:H.models}, \ref{sec:ZImodels}, and \ref{sec:zicrm}, we derive the formulas of likelihood equations for obtaining the MLE and Fisher information matrix for hurdle regression models (HRM), zero-inflated regression models (ZIRM), and zero-inflated continuous regression models (ZICRM), respectively. In those sections, the original observations are $\{(Y_i, {\mathbf x}_i), i=1, \ldots, n\}$, where the response $Y_i$ given the covariates ${\mathbf x}_i$ following HRM, ZIRM, or ZICRM.

In this section, to discuss the asymptotic properties of the MLEs $\hat{\boldsymbol\gamma}, \hat{\boldsymbol\beta}_1$~, $\ldots, \hat{\boldsymbol\beta}_b$~, we assume that: {(i)} the covariates are also random, denoted as ${\mathbf X}_i = (X_{i1}, \ldots, X_{id})^T \in \mathbb{R}^d$, such that, ${\mathbf X}_1, \ldots, {\mathbf X}_n$ are iid from some given distribution $F_{\mathbf X}$; 
{\it (ii)} $Y_i\mid {\mathbf X}_i$ follows 
$f(y\mid \phi({\mathbf X}_i), \boldsymbol\theta({\mathbf X}_i))$, where $\phi({\mathbf X}) = g^{-1}\left({\mathbf G}({\mathbf X})^T \boldsymbol\gamma\right)$ with ${\mathbf G}({\mathbf X}) = (r_1({\mathbf X}), \ldots, r_s({\mathbf X}))^T \in \mathbb{R}^s$, and $\boldsymbol\theta({\mathbf X}) = (\theta_1({\mathbf X}),$ $\ldots, \theta_b({\mathbf X}))^T \in \mathbb{R}^b$ with $\theta_j({\mathbf X}) = h_j^{-1}({\mathbf B}_j({\mathbf X})^T \boldsymbol\beta_j)$ and ${\mathbf B}_j({\mathbf X}) = (q_{j1}({\mathbf X}), \ldots,$ $q_{j t_j}({\mathbf X}))^T \in \mathbb{R}^{t_j}$. Here $f(y\mid \phi({\mathbf X}_i), \boldsymbol\theta({\mathbf X}_i))$ stands for HRM \eqref{eq:ZA_prob_model}+\eqref{eq:ZARM}, ZIRM \eqref{eq:zi_prob_model}+\eqref{eq:ZARM} or ZICRM \eqref{eq:zic_prob_model}+\eqref{eq:ZARM}. 

We let ${\mathbf Z}_i = ({\mathbf X}_i^T, Y_i)^T$, $i=1, \ldots, n$. Then ${\mathbf Z}_1, \ldots, {\mathbf Z}_n$ are iid from the joint distribution of covariates ${\mathbf X}$ and response $Y$, denoted by $F_{\mathbf Z}$ or $F_{{\mathbf X}, Y} = F_{\mathbf X}\cdot F_{Y\mid {\mathbf X}}$~, with parameters $\boldsymbol\pi = (\boldsymbol\gamma^T, \boldsymbol\beta_1^T, \ldots, \boldsymbol\beta_b^T)^T \in \mathbb{R}^p$. Suppose $F_{\mathbf X}$ has a probability density function (pdf) or mass function (pmf) $f_{\mathbf X}$ which is free of $\boldsymbol{\pi}$. Then the log-likelihood function of parameters $\boldsymbol\pi = (\boldsymbol\gamma^T, \boldsymbol\beta_1^T, \ldots, \boldsymbol\beta_b^T)^T \in \mathbb{R}^p$ is
\[
l_n(\boldsymbol\pi) = \sum_{i=1}^n \log f(Y_i\mid \phi({\mathbf X}_i), \boldsymbol\theta({\mathbf X}_i)) + \sum_{i=1}^n \log f_{\mathbf X}({\mathbf X}_i)
\]
and the likelihood equations are
\begin{equation}\label{eq:linear_equations}
\frac{\partial l_n(\boldsymbol\pi)}{\partial \boldsymbol\gamma}=0, \>\>\>
\frac{\partial l_n(\boldsymbol\pi)}{\partial \boldsymbol\beta_j}=0,\> j=1,\ldots, b
\end{equation}
Since $f_{\mathbf X}$ does not depend on $\boldsymbol{\pi}$, $\partial l_n(\boldsymbol\pi)/\partial \boldsymbol{\pi}$ takes the same form as $\partial l(\boldsymbol\pi)/\partial \boldsymbol{\pi}$ in Sections~\ref{sec:H.models}, \ref{sec:ZImodels}, \ref{sec:zicrm} for HRM, ZIRM, and ZICRM, respectively. 

Under regularity conditions (see, e.g., (A0) $\sim$ (A2) in Section~6.3 of \cite{lehmann1998theory} and (A) $\sim$ (D) in Section~6.5 of \cite{lehmann1998theory}), we obtain the following theorem as  a direct application of Theorem~5.1 in \cite{lehmann1998theory}), which justifies the consistency of MLE and can be used for constructing the confidence intervals of regression parameters. Examples can be found in Section~\ref{sec:simulation_study}.

\begin{theorem}\label{thm:consistent_mle_fisher}
Let ${\mathbf Z}_1, \ldots, {\mathbf Z}_n$ be iid from $F_{\mathbf Z}$~. Under regularity conditions, with probability tending to $1$ as $n\rightarrow\infty$, there exist solutions $\hat{\boldsymbol\pi}_n$ of \eqref{eq:linear_equations}, such that, {\it (a)} $\hat{\boldsymbol{\pi}}_n \rightarrow \boldsymbol{\pi}$ in probability, as $n$ goes to infinity;
{\it (b)} $\sqrt{n}(\hat{\boldsymbol{\pi}}_n - \boldsymbol{\pi}) \stackrel{\mathcal D}{\rightarrow} N_p({\mathbf 0}, {\mathbf F}(\boldsymbol{\pi})^{-1})$, as $n$ goes to infinity, where ${\mathbf F}(\boldsymbol{\pi})$ is described in \eqref{eq:fisher}.
\end{theorem}

Under regularity conditions, ${\mathbf F}(\boldsymbol{\pi})$ with more detailed expressions are provided in Theorems~\ref{thm:fisher.h} for HRM, Theorem~\ref{thm:fisher} for ZIRM, and Theorem~\ref{thm:fisher.zic} for ZICRM.

\section{Numerical Comparison of Confidence Intervals}\label{sec:simulation_study}

We compare Wald confidence intervals based on the derived Fisher
information matrix with percentile bootstrap intervals for two fitted
models: a zero-inflated Poisson (ZIP) regression model and a
zero-inflated negative binomial (ZINB) regression model. The purpose of
this comparison is to provide a numerical illustration of the two
interval-construction methods.

For each fitted model, the sample size was set to $n=1000$. We generated $B=500$ bootstrap samples by
resampling the observation pairs $(x_i,y_i)$ with replacement and
refitting the model to each sample. Let
$\widehat{\theta}^{(1)}_j,\ldots,\widehat{\theta}^{(B)}_j$ denote the
bootstrap estimates of a parameter $\theta_j$. The percentile bootstrap
interval is defined by the empirical 0.025 and 0.975 quantiles of these
estimates.

For comparison, the Fisher-information-based Wald interval is
\[
\widehat{\theta}_j
\pm
1.96\left\{\widehat{I}^{-1}(\widehat{\theta})_{jj}\right\}^{1/2},
\]
where $\widehat{I}(\widehat{\theta})$ is the estimated Fisher information
matrix evaluated at the maximum likelihood estimate.

\subsection{ZIP regression}\label{sec:ZIP_regression}

The covariate vector is
$\boldsymbol{x}_i=(1,x_{i2},x_{i3},x_{i4})^{T}$, where the three nonconstant
covariates were independently generated
from a standard normal distribution. The model was specified as
\[
 \operatorname{logit}(\phi_i)
   =\boldsymbol{x}_i^{T}\boldsymbol{\gamma},
 \qquad
 \log(\lambda_i)
   =\boldsymbol{x}_i^{T}\boldsymbol{\beta},
\]
with
\[
 \boldsymbol{\gamma}=(-2.1,0.5,-0.2,0.7)^{T},
 \qquad
 \boldsymbol{\beta}=(0,-0.9,0.11,1.19)^{T}.
\]

Supplementary Table~\ref{ZIP.sim} shows that the two methods generally produce similar
intervals. The largest difference occurs for $\gamma_2$: both intervals
contain its true value, although the bootstrap interval is more asymmetric
about it.

\subsection{ZINB regression}\label{sec:ZINB_regression}

For the ZINB model, we use
\[
 \operatorname{logit}(\phi_i)
   =\boldsymbol{x}_i^{T}\boldsymbol{\gamma},\qquad
 \log(r_i)
   =\boldsymbol{x}_i^{T}\boldsymbol{\beta}_1,\qquad
 \operatorname{logit}(p_i)
   =\boldsymbol{x}_i^{T}\boldsymbol{\beta}_2,
\]
where

$\boldsymbol{\gamma}=(-2.5,0.30,-0.20,0.50)^{T},
 \boldsymbol{\beta}_1 =(-0.20,-0.85,0.11,-0.16)^{T}$, and $
 \boldsymbol{\beta}_2
   =(-0.30,-0.53,0.15,0.30)^{T}.$

As shown in Table~\ref{ZINB.sim}, the Fisher-information intervals are
substantially shorter for most parameters. In particular, the bootstrap
interval for $\beta_{01}$ contains zero, whereas the Fisher-information
interval does not. These results illustrate the computational and potential
efficiency advantages of the analytical information matrix, but a systematic
comparison requires empirical coverage probabilities over independently
generated datasets.

\begin{table}[htbp]
\caption{ZINB Regression: Bootstrap Confidence Interval vs. Fisher Information Matrix Confidence Interval}
\label{ZINB.sim}
\begin{center}
\footnotesize
\begin{tabular}{|l|l|l|l|l|l|}
\hline \bf Parameter & \bf True Value & \multicolumn{2}{|l|} { \bf Bootstrap Cl } & \multicolumn{2}{|l|} { \bf Fisher-information CI } \\
\hline & & Confidence Interval & Length & Confidence Interval & Length \\
\hline $\gamma_0$& -2.5 & (-3.231, -1.881) &1.35 &(-2.997, -2.141)& \bf 0.856\\
\hline $\gamma_1$&0.30 &(0.198, 0.381) &0.183 &(0.246, 0.513) &0.267\\
\hline $\gamma_2$&-0.20 &(-0.391, -0.059) &0.332 &(-0.403, -0.064) &0.339 \\
\hline $\gamma_3$&0.50 &(0.431, 0.620) &0.189 &(0.435, 0.668) &0.233\\
\hline $\beta_{01}$&-0.20 &\bf (-0.311, 0.040) & 0.351&(-0.259, -0.177) &0.082\\
\hline $\beta_{11}$&-0.85 &(-0.910, -0.774) &0.136 &(-0.871, -0.838) &0.033\\
\hline $\beta_{21}$&0.11 &(0.087, 0.201) &0.114 &(0.084, 0.128) &0.044\\
\hline $\beta_{31}$&-0.16 &(-0.188, -0.125) &0.063 &(-0.172, -0.136) &0.036\\
\hline $\beta_{02}$&-0.30 &(-0.458, -0.192) &0.266 &(-0.419, -0.282) &0.137\\
\hline $\beta_{12}$&-0.53 &(-0.587, -0.416) &0.171 &(-0.561, -0.446) &0.115\\
\hline $\beta_{22}$&0.15 &(0.090, 0.266) &0.176 &(0.139, 0.219) &0.08\\
\hline $\beta_{32}$&0.30 &(0.202, 0.322) &0.12 &(0.298, 0.346) &0.048\\
\hline
\end{tabular}
\normalsize
\end{center}
\end{table}

Overall, the Fisher-information and percentile bootstrap methods produce intervals of comparable length for the ZIP model, whereas the Fisher-information intervals are shorter for several parameters in the reported ZINB example. The Fisher-information approach also avoids the repeated model fitting required by the bootstrap. However, shorter intervals do not necessarily imply better inference, because their empirical coverage must also be considered. Bootstrap intervals remain useful when the information matrix is difficult to obtain or when the asymptotic approximation may be unreliable.

\section{Two Real Applications}\label{sec:application}

In this section, we apply our model selection procedure to two real applications. The first application is related to modeling insurance claim data to predict the number of claims. The second application is related to the public health area to predict the number of physician office visits. 


\subsection{Application to Insurance Claim Data}
\label{sec:insurance}

Insurance claim counts are typically right-skewed and contain a large proportion of zeros. Poisson regression is commonly used for modeling insurance claim data, but its equidispersion assumption may be too restrictive. Negative binomial regression accommodates overdispersion, whereas zero-inflated and hurdle models account explicitly for excess zeros. Previous insurance applications have considered Poisson and negative binomial regression \citep{renshaw1994modelling,antonio2010multilevel,david2015modeling}, as well as zero-inflated models for claim counts and motor-vehicle crashes \citep{lee2002modeling,yip2005modeling,mouatassim2012poisson}.

We apply the proposed framework to the \texttt{dataCar} dataset described by \citet{de2008generalized}. The dataset contains 67,856 one-year vehicle insurance policies issued during 2004--2005. The response is the number of claims, and the predictors are vehicle value (in units of \$10,000), exposure (between 0 and 1), and vehicle age (coded from 1, the youngest category, to 4). As shown in Table~\ref{insuranceper}, more than 93\% of the observed claim counts are zero. The sample mean and variance are 0.0728 and 0.0773, respectively, indicating substantial zero inflation and slight overdispersion.

The analysis compares 14 regression models obtained by combining zero-inflated and hurdle formulations with Poisson, negative binomial, beta-binomial, and beta-negative-binomial baseline distributions. Unlike conventional specifications that hold the dispersion or shape parameters fixed, the proposed framework also includes models in which these parameters depend on covariates. We consider logit, probit, log-log, and complementary log-log links for the zero-modification probability $\phi_i$. All models are estimated by maximum likelihood and compared using AIC and BIC. Thus, the analysis evaluates the effects of the covariates while allowing for excess zeros, overdispersion, and covariate-dependent distributional heterogeneity.

Both criteria select the zero-inflated beta-negative-binomial (ZIBNB) model with a logit link for $\phi_i$. Among the 14 models and four link functions considered, ZIBNB with a logit link provided the best fit, achieving the lowest AIC (30305.09) and BIC (30451.09) (Supplementary Tables  \ref{AIC-car}  and \ref{BIC-car}).

\subsubsection{Parameters estimates and confidence intervals}
\label{sec:parameter_estimate}

In this section, we constructed confidence intervals for all the estimated parameters in our model using the Fisher information matrix derived in Section \ref{sec::fisher_zi}. Table \ref{ZIBNB.FI.car} summarizes the estimation results for the parameters ($\hat \gamma, \hat \beta_1, \hat \beta_2, \hat \beta_3$) which correspond to ($\phi, r, \alpha, \beta$), along with their confidence intervals using the Fisher information result. The final column provides a summary of the results, representing the absolute values of estimated values divided by the length of the confidence interval. ($ | \frac{Estimated value}{Length }|$) which is utilized for variable selection.

\begin{figure*}[!ht] 
\begin{center}
\includegraphics[width=0.83\linewidth]{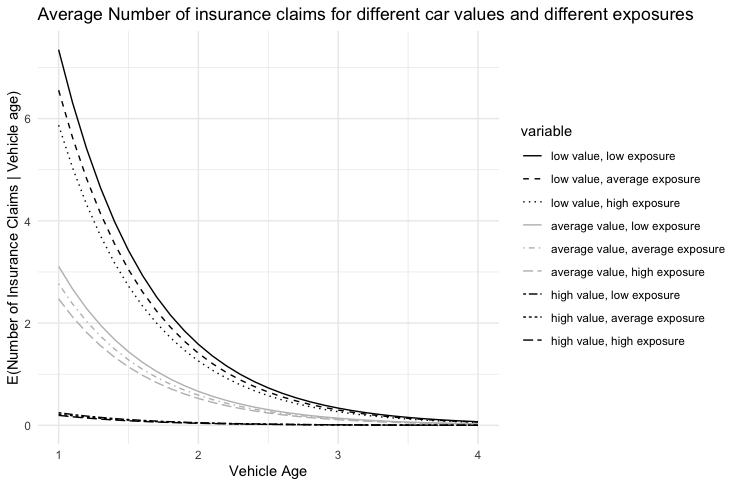}
\caption{The average insurance claims given vehicle age (1, 2, 3, 4 years) for low value car (10.1K), average value car (17.7K), high value car (40K), and low exposure (0.22), medium exposure (0.47), and high exposure (0.71)}
\label{CarEstimationPlot}
\end{center}
\end{figure*}

For a more in-depth examination of the estimated parameters, we generated plots depicting the expected number of insurance claims for vehicle ages of 1, 2, 3, and 4 years. During this analysis, we observed a few intriguing patterns. Figure \ref{CarEstimationPlot} reveals that, in general, the average insurance claim decreases as the age of the car increases. Additionally, high-value cars tend to have fewer insurance claims on average compared to medium-value and low-value cars. Regardless of the car's value, vehicles with low exposures tend to have more insurance claims on average compared to those with average exposures and high exposures.

\subsubsection{Variable selection}\label{sec:variable_selection}

In this section, we use variable selection to achieve the model with the smallest $AIC$.
We first explored adding different interactions to see how the AIC changed, and we noticed that adding the interaction between \textbf{veh\_value} and \textbf{exposure} to the design matrix reduced the AIC from 30305.09 to 28080.11. As a result, the new estimated parameters are summarized in table \ref{additeractionCar}. 

Next we performed variable selection procedure as follows. In each step, the variable with minimum $| \frac{Estimated value}{Length}|$ (last column in table\ref{ZIBNB.FI.car}) is selected. The $AIC$ values of the models with and without the variable are compared. If removing the variable decreases the $AIC$ value, the variable will be removed from the model and the baseline $AIC$ will be updated. The variable will be kept otherwise.  
The variable selection continues until all variables are tested. 
For example, the first variable tested was $\beta_{31} (veh\_age)$  and the $AIC$ decreased from $30305.09$ to $24022.65$. Therefore, $\beta_{31}$ was removed. 
We ended up removing 7 variables in the following order: $\beta_{31} (veh\_age)$, $\beta_{11} (veh\_value)$, $\beta_{21} (veh\_exposure)$, $\gamma_{0} (intercpet)$, $\beta_{23} (veh\_exposure)$, $\gamma_{2} (veh\_exposure)$, and $\gamma_{3} (veh\_value)$. 
The final model summary using variable selection is shown in table \ref{variable.select.ca4} . So, the final model has 9 parameters with the $AIC = 15433.46$. 

\subsection{Application to medical care}\label{sec:medical_data}

In this section, we apply our zero-inflated and hurdle regression model to the ``DebTrived'' data which is available in the ``MixAll'' R package. Deb and Trivedi (1997) conducted an analysis of data pertaining to 4,406 individuals aged 66 and over, all of whom were beneficiaries of Medicare, a publicly funded insurance program. This dataset was originally sourced from the US National Medical Expenditure Survey (NMES) for the years 1987-88 and is accessible in the data archive of the Journal of Applied Econometrics.

\begin{figure*}[!ht] 
\begin{center}
\includegraphics[width=0.50\linewidth]{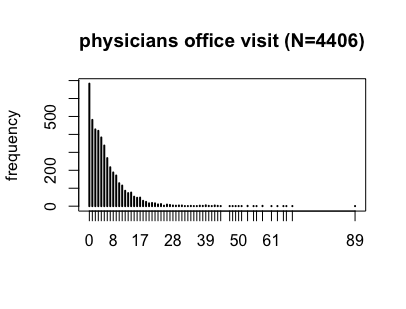}
\caption{ The percentage of zero for dependent variable ``of'' in DebTrivedi.}
\label{ofphist}
\end{center}
\end{figure*}

The primary objective of this study is to develop a model that characterizes the demand for medical care, specifically in terms of the number of physician office visits. Figure~\ref{ofphist} shows that the response variable \textbf{``physicians office visits''} is highly right skewed. The mean of the data is 5.774399 and variance is 45.68712 which is greater than the mean.

The dependent variable is the number of physician office visits``of'' which is sparse. The chosen predictors are the health status variables {\bf hosp} (number of hospital stays), {\bf numchron} (number of chronic conditions), {\bf school} (number of years of education), {\bf gender}, {\bf health} (self-perceived health status), and {\bf privins} (private insurance indicator).

To facilitate a meaningful comparison of our model with a baseline result, we have opted to select variables that are identical to those used in \cite{zeileis2008regression}.
We applied 14 different zero-inflated and zero-altered models using 4 link functions for $\phi$ and we conclude that Zero-inflated Beta Negative Binomial (ZIBNB) with probit link has the smallest AIC and BIC compared to the other regression models. 

Among the 14 models and four link functions considered, ZIBNB with a probit link provided the best fit, achieving the lowest AIC (17897.61) and BIC (18102.11) (Supplementary Tables \ref{AIC-deb} and Table \ref{BIC-deb}).

\subsubsection{Parameter estimates and confidence intervals}
\label{sec:parameter_estimate_medical_care}

In this section, we constructed confidence intervals for all the estimated parameters based on the chosen model (ZIBNB with probit link). Table \ref{ZIBNB.FI2} summarizes the estimation results using the Zero-inflated beta negative binomial (ZIBNB) with probit link. The estimated parameters are ($\hat \gamma, \hat \beta_1, \hat \beta_2, \hat \beta3$) which corresponds to ($\phi, r, \alpha, \beta$). Also, the confidence interval for each parameter is shown using Fisher information. 

\begin{figure*}[!ht] 
\begin{center}
\includegraphics[width=0.63\linewidth]{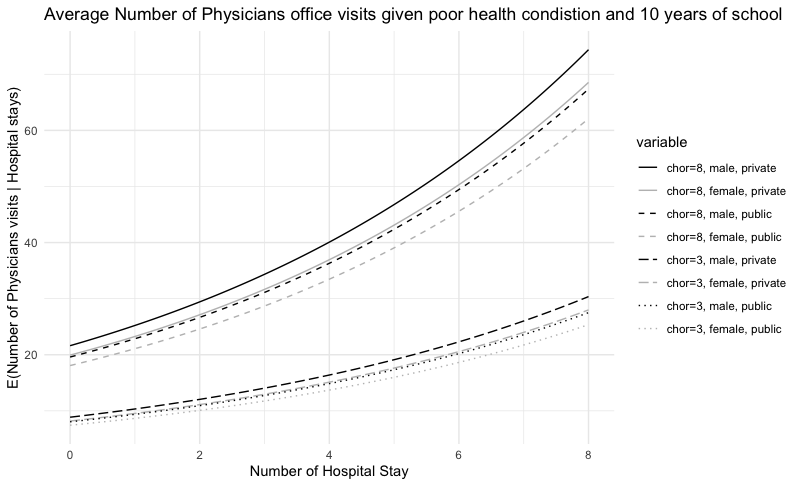}
\caption{The average number of patients office visits given the number of hospital stays (1,...,8) for patients with 10 years of school education and poor health conditions having different chronic conditions (3 and 8) and having either public or private insurance between female and male}
\label{DebTrivediEstimationPlot}
\end{center}
\end{figure*}

In order to efficiently interpret the meaning of all the parameters estimates, we plotted the average number of physicians office visits given the number of hospital stay (1-8 day). In addition, we have made adjustments to other parameters, including the number of chronic diseases, gender, and whether patients are covered by public or private insurance for all patients who have 10 years of school education.
Figure \ref{DebTrivediEstimationPlot}  illustrates the average number of patient office visits across various hospital stays. It is noticeable that, on average, males tend to have a greater number of hospital stays compared to females.
Furthermore, patients with eight chronic conditions tend to have a higher average number of hospital stays than those with fewer chronic conditions. Additionally, patients with private insurance have a higher average number of hospital stays than those with public insurance.

\subsubsection{Variable selection}
\label{sec:variable_selection_medical_care}

In this section, we apply backward selection to achieve the optimal model with the lowest $AIC$. In order to perform backward selection considering all the 32 variables, we remove each variable one by one and record the $AIC$ result. Then the variable with the smallest $AIC$ is removed the procedure continues using 31 variables. The procedure of variable reduction continues until the $AIC$ does not decrease anymore. 
The full model with 32 variables has $AIC=17897.61$.
We ended up removing 7 variables performing backward selection in the following order, $\beta_{20} (intercept)$ with $AIC = 6595.79$, $\beta_{11} (hosp)$ with $AIC = 2659$, then $\beta_{27} (privins.yes)$ with $AIC = 2170.406$, and $\beta_{34} (gender.male) $ with $AIC = 1761.048$, and $\beta_{35} (health.poor)$ with $AIC = 1514.561$, and $\beta_{36} (health.excellent)$ with $AIC = 1385.746$, and $\beta_{37} (privins.yes)$ with $AIC = 1151.324$ and after that no more $AIC$ reduction was observed. 
The final model has 25 variables. The parameter estimation results and $AIC$ are summarized in table \ref{Varselect.debtrivedi}. 


\section{Conclusion}
\label{sec:conclusion}

In this paper, we developed a unified regression framework for modeling hurdle and zero-inflated models, called Hurdle Regression Model (HRM), and Zero-inflated Regression Models (ZIRM). The framework includes standard models, such as the zero-inflated Poisson (ZIP) and zero-inflated negative binomial (ZINB) models with fixed dispersion, and extends them to more flexible specifications, including ZINB models with covariate-dependent dispersion, beta-binomial models with covariate-dependent shape parameters, and the zero-inflated beta-negative binomial (ZIBNB) model. The corresponding hurdle models are obtained within the same general framework.

For this model class, we derived general expressions for the Fisher information matrix and used them to construct Wald confidence intervals. The numerical results show that these intervals are comparable in length to percentile bootstrap intervals for the ZIP model and generally shorter for the ZINB model, while avoiding repeated model fitting. Bootstrap inference remains useful when the information matrix is difficult to obtain or the asymptotic approximation is questionable.

We applied the proposed framework to insurance claim and medical-care data, comparing 14 models under four different link functions for $\phi$. Based on AIC and BIC, the ZIBNB model with a logit link provided the best fit for the insurance data, while the ZIBNB model with a probit link was preferred for the medical-care data. These applications demonstrate the flexibility of the proposed framework and the importance of allowing both the zero-inflation component and the baseline distributional parameters to depend on covariates. In addition, we incorporated two variable selection approaches to identify the optimal model using two distinct methods.

Overall, the proposed framework provides a flexible approach to modeling zero-inflated and hurdle count data while accommodating covariate-dependent distributional parameters.






\bibhang=1.7pc
\bibsep=2pt
\fontsize{9}{14pt plus.8pt minus .6pt}\selectfont
\renewcommand\bibname{\large \bf References}
\expandafter\ifx\csname
natexlab\endcsname\relax\def\natexlab#1{#1}\fi
\expandafter\ifx\csname url\endcsname\relax
  \def\url#1{\texttt{#1}}\fi
\expandafter\ifx\csname urlprefix\endcsname\relax\def\urlprefix{URL}\fi

\section*{Supplementary Materials}

\textbf{S1 Proofs and More Theorems}: Detailed proofs of the main theoretical results for the hurdle and zero-inflated regression models. In addition, supporting results needed to derive the Fisher information matrices for specific baseline distributions; 
\textbf{S2 Additional examples}: Detailed derivations of the Fisher information matrices for the zero-inflated Poisson and zero-inflated negative binomial regression models; 
\textbf{S3 Additional tables}: Complete model-selection results and additional parameter estimates for the insurance claim and medical-care applications.


 \bibliographystyle{chicago}      
\bibliography{Bibliography}  

\vskip .65cm
\noindent
Department of Mathematics\\ California State University-San Bernardino
\vskip 2pt
\noindent
E-mail: Hani.Aldirawi@csusb.edu
\vskip 2pt

\noindent
Division of Pediatric Pulmonary Medicine\\ UPMC Children’s Hospital of Pittsburgh 
University of Pittsburgh
\vskip 2pt
\noindent
E-mail: NID201@pitt.edu

\noindent
Department of Mathematics, Statistics, and Computer Science\\ University of Illinois at Chicago
\vskip 2pt
\noindent
E-mail: jyang06@uic.edu


\clearpage
\setcounter{page}{1}
\def\thepage{S\arabic{page}}



\begin{center}
    
{\Large\bf Model Selection and Regression Analysis for\\ Zero-inflated and Zero-altered Data}
\vspace{.25cm}

Hani Aldirawi$^1$, Niloufar Dousti Mousavi$^2$, Jie Yang$^3$
\vspace{.4cm}

{\it $^1$California State University-San Bernardino, $^2$University of Pittsburgh,}

{\it and
$^3$University of Illinois Chicago}

\vspace{.55cm}
{\bf Supplementary Material}
\end{center}
\vspace{.55cm}
\par

\begin{description}
   \item[\textbf{S1}] Proofs and More Theorems
  \item[\textbf{S2}] Additional Examples
  \item[\textbf{S3}] Additional Tables
\end{description}

\renewcommand{\thesection}{S\arabic{section}}
\setcounter{section}{0}
\setcounter{equation}{0}
\def\theequation{S\arabic{section}.\arabic{equation}}
\setcounter{table}{0}
\def\thetable{S.\arabic{table}}
\setcounter{figure}{0}
\def\thefigure{S.\arabic{figure}}

\fontsize{12}{14pt plus.8pt minus .6pt}\selectfont

\section{Proofs and More Theorems}\label{sec:proofs}

\medskip\noindent
{\bf Proof of Theorem~\ref{thm:hurdle_regression_mle}:}
Recall that 
\[
Y_i \sim f_{\rm ZA}(y \mid \phi_i, \boldsymbol\theta_i) = \phi_{i} {\mathbf 1}_{\{y=0\}} + (1-\phi_i) f_{\rm tr}(y|\boldsymbol\theta_i) {\mathbf 1}_{\{y\neq 0\}} 
\]
where $f_{\rm tr}(y|\boldsymbol\theta_i) = f_{\boldsymbol\theta_i}(y)/[1-p_0(\boldsymbol\theta_i)]$ is the distribution function, such as probability density function (pdf) or probability mass function (pmf), of the truncated baseline distribution. For regression coefficients $\boldsymbol\gamma, \boldsymbol\beta_1, \ldots, \boldsymbol\beta_b$ satisfying $g(\phi_i)={\mathbf G}_i^{T}\boldsymbol\gamma$ and $h_{j}(\boldsymbol\theta_{ij})={\mathbf B}_{ij}^{T}\boldsymbol\beta_j$, $j=1, \ldots, b$, the log-likelihood function with given data $\{(y_i, {\mathbf x}_i)\mid i=1,\ldots, n\}$ is
\[
l(\boldsymbol\gamma, \boldsymbol\beta_1, \cdots, \boldsymbol\beta_d)=\sum_{i=1}^{n}\log \phi_{i} {\mathbf 1}_{\{y_i=0\}} +\sum_{i=1}^{n}\log (1-\phi_i){\mathbf 1}_{\{y_i\neq0\}} +\sum_{i=1}^{n}\log f_{\rm tr}(y_i|\theta_i){\mathbf 1}_{\{y_i\neq0\}}  
\]
Since $\phi_i$'s and $\boldsymbol\theta_i$'s are separable, then 
$$\hat{\boldsymbol\gamma}={\rm argmax}_{\boldsymbol\gamma} \left[\sum_{i=1}^{n}\log \phi_{i} {\mathbf 1}_{\{y_i=0\}} +\sum_{i=1}^{n}\log (1-\phi_i){\mathbf 1}_{\{y_i\neq0\}}\right]$$
which is the MLE for a regular GLM with binary responses. In the mean time,
\[
(\hat{\boldsymbol\beta}_1, \cdots, \hat{\boldsymbol\beta}_b)={\rm argmax}_{(\boldsymbol\beta_1, \ldots, \boldsymbol\beta_b)} \sum_{i=1}^{n}\log f_{\rm tr}(y_i|\boldsymbol\theta_i){\mathbf 1}_{\{y_i\neq0\}}  
\]
which is the MLE for the zero-truncated regression model on observations with nonzero responses.
\hfill{$\Box$}

\medskip\noindent
{\bf Proof of Lemma~\ref{lem:hurdle_dl_dpi}}

For hurdle regression model~\eqref{eq:ZA_prob_model} associated with~\eqref{eq:ZARM}, the log-likelihood function is
\begin{eqnarray*}
l(\boldsymbol\pi)
&=& \sum_{i=1}^n \log (\phi_i) {\mathbf 1}_{\{Y_i= 0\}}+\sum_{i=1}^n \log (1-\phi_i) {\mathbf 1}_{\{Y_i\neq 0\}} \\
& & +\ \sum_{i=1}^n \log f_{\boldsymbol\theta_i}(Y_i) {\mathbf 1}_{\{Y_i\neq 0\}}-\sum_{i=1}^n\log \left[1- p_0({\boldsymbol\theta}_i)\right] {\mathbf 1}_{\{Y_i\neq 0\}}
\end{eqnarray*}

In order to simplify the notations, we let
\begin{eqnarray*}
P_i &=& P(Y_i=0) = \phi_i \\
{\mathbf A}_i &=& \frac{1}{1-\phi_i}\cdot (g^{-1})'({\mathbf G}_i^T \boldsymbol\gamma) {\mathbf G}_i = \frac{1}{1-\phi_i} {\mathbf H}_i \> \in \mathbb{R}^s\\
{\mathbf K}_i &=& \frac{1}{\phi_i}(g^{-1})'({\mathbf G}_i^T \boldsymbol\gamma) {\mathbf G}_i = \frac{1-\phi_i}{\phi_i}{\mathbf A}_i\\
h_{ij}(Y_i) &=& \frac{\partial \log f_{\boldsymbol\theta_i}(Y_i)}{\partial \theta_{ij}}  \in \mathbb{R}\\
{\mathbf C}_{ij} &=& (h_j^{-1})'({\mathbf B}_{ij}^T\boldsymbol\beta_j) {\mathbf B}_{ij}  \in \mathbb{R}^{t_j}\\
{\mathbf T}_{ij} &=& \frac{p_0({\boldsymbol\theta}_i)}{1- p_0({\boldsymbol\theta}_i)} \cdot \frac{\partial \log p_0({\boldsymbol\theta}_i)}{\partial \theta_{ij}}\cdot {\mathbf C}_{ij} \in \mathbb{R}^{t_j}
\end{eqnarray*}

Then it can be verified that
\begin{eqnarray*}
\frac{\partial l}{\partial \boldsymbol\gamma} &=& 
\sum_{i=1}^n {\mathbf K}_i {\mathbf 1}_{\{Y_i=0\}} - \sum_{i=1}^n {\mathbf A}_i {\mathbf 1}_{\{Y_i\neq 0\}}\\
\frac{\partial l}{\partial \boldsymbol\beta_j} &=& 
\sum_{i=1}^n h_{ij}(Y_i) {\mathbf C}_{ij} {\mathbf 1}_{\{Y_i\neq 0\}} + \sum_{i=1}^n {\mathbf T}_{ij} {\mathbf 1}_{\{Y_i\neq 0\}}\\
E\left(\frac{\partial l}{\partial \boldsymbol\gamma}\right) &=& \sum_{i=1}^n\frac{1-\phi_i}{\phi_i} {\mathbf A}_i  P_i - \sum_{i=1}^n {\mathbf A}_i(1- P_i) =\ 0\\
E\left(\frac{\partial l}{\partial \boldsymbol\beta_j}\right) &=&
\sum_{i=1}^n {\mathbf C}_{ij} E\left[h_{ij}(Y_i)  {\mathbf 1}_{\{Y_i\neq 0\}}\right] + \sum_{i=1}^n {\mathbf T}_{ij} (1-P_i)\\ 
&=& \sum_{i=1}^n {\mathbf C}_{ij} \left\{ E\left[\frac{\partial \log f_{\boldsymbol\theta_i}(Y_i)}{\partial \theta_{ij}} {\mathbf 1}_{\{Y_i\neq 0\}}\right] +\frac{p_0({\boldsymbol\theta}_i)}{1-p_0({\boldsymbol\theta}_i)} \frac{\partial \log p_0({\boldsymbol\theta}_i)}{\partial \theta_{ij}} (1 - \phi_i) \right\} \\
&=& \sum_{i=1}^n {\mathbf C}_{ij} \frac{1 - \phi_i}{1-p_0({\boldsymbol\theta}_i)} \left\{ E\left[\frac{\partial \log f_{\boldsymbol\theta_i}(Y_i')}{\partial \theta_{ij}} {\mathbf 1}_{\{Y_i'\neq 0\}}\right] + \frac{\partial \log p_0({\boldsymbol\theta}_i)}{\partial \theta_{ij}}  p_0({\boldsymbol\theta}_i) \right\}\\
&=& \sum_{i=1}^n {\mathbf C}_{ij} \frac{1-\phi_i}{1-p_0({\boldsymbol\theta}_i)} E\left[\frac{\partial \log f_{\boldsymbol\theta_i}(Y_i')}{\partial \theta_{ij}}\right]   
\end{eqnarray*}	
where $Y_i' \sim f_{\boldsymbol\theta_i}$, a baseline distribution. Note that if $E\left[\partial \log f_{\boldsymbol\theta_i}(Y_i')/\partial \theta_{ij}\right] = 0$ for $i=1, \ldots, n$, then $E\left(\partial l/\partial \boldsymbol\beta_j\right) = 0$ for $j=1, \ldots, b$. 
\hfill{$\Box$}

\noindent\medskip
Instead of proving Theorem~\ref{thm:fisher.h} directly, we derive the below theorem for more general situations.

\begin{theorem}\label{thm:fisher.h.general}
Suppose the log-likelihood function $l$ is differentiable. Then the Fisher information matrix~\eqref{eq:fisher} of the hurdle regression model~\eqref{eq:ZA_prob_model}$+$\eqref{eq:ZARM} is given by 
\footnotesize
\begin{eqnarray*}
E\left(\frac{\partial l}{\partial \boldsymbol{\gamma}}  \frac{\partial l}{\partial \boldsymbol{\gamma}^T}\right) &=& \sum_{i=1}^n  \frac{1}{\phi_i(1-\phi_i)}  {\mathbf H}_i {\mathbf H}_i^T\\
E\left(\frac{\partial l}{\partial \boldsymbol{\gamma}} \cdot \frac{\partial l}{\partial \boldsymbol{\beta_l}^{T}}\right) &=&  -\sum_{i=1}^n \frac{1}{1-p_0({\boldsymbol\theta}_i)}E\left[\frac{\partial \log f_{\theta_i}(Y_i')}{\partial \theta_{il}}\right]  {\mathbf H}_{i} {\mathbf C}_{il}^{T}\\
E\left(\frac{\partial l}{\partial {\boldsymbol\beta}_s} \cdot \frac{\partial l}{\partial {\boldsymbol\beta}_t^{T}}\right) &=& \left[\sum_{i=1}^n \frac{1-\phi_i}{1-p_0(\boldsymbol\theta_i)} e_{is} {\mathbf C}_{is}\right] \cdot \left[\sum_{i=1}^n \frac{1-\phi_i}{1-p_0(\boldsymbol\theta_i)} e_{it} {\mathbf C}_{it}\right]^T - \sum_{i=1}^n  \left[ \frac{1-\phi_i}{1-p_0(\boldsymbol\theta_i)} \right]^{2}e_{is}e_{it}{\mathbf C}_{is} {\mathbf C}_{it}^T\\
	&+& \sum_{i=1}^n  \frac{(1-\phi_i)p_0(\boldsymbol\theta_i)}{\left[1-p_0(\boldsymbol\theta_i)\right]^{2}}  \left[ e_{is} \frac{\partial \log p_0({\boldsymbol\theta}_i)}{\partial \theta_{it}} + e_{it} \frac{\partial \log p_0({\boldsymbol\theta}_i)}{\partial \theta_{is}} - \frac{\partial \log p_0({\boldsymbol\theta}_i)}{\partial \theta_{is}} \frac{\partial \log p_0({\boldsymbol\theta}_i)}{\partial \theta_{it}}\right] {\mathbf C}_{is} {\mathbf C}_{it}^T\\
&+& \sum_{i=1}^n  \frac{1-\phi_i}{1-p_0(\boldsymbol\theta_i)}e_{ist}{\mathbf C}_{is} {\mathbf C}_{it}^T 
\end{eqnarray*}	
\normalsize
where ${\mathbf H}_i = (g^{-1})'({\mathbf G}_i^T \boldsymbol\gamma) {\mathbf G}_i  \in \mathbb{R}^s$, ${\mathbf C}_{ij} = (h_j^{-1})'({\mathbf B}_{ij}^T {\boldsymbol\beta}_j) {\mathbf B}_{ij}  \in \mathbb{R}^{t_j}$, $e_{is} = E\left[ \frac{\partial \log f_{\boldsymbol\theta_i}(Y_i')}{\partial \theta_{is}}\right]$, $e_{ist} = E\left[ \frac{\partial \log f_{\boldsymbol\theta_i}(Y_i')}{\partial \theta_{is}} \cdot\right.$ $\left. \frac{\partial \log f_{\boldsymbol\theta_i}(Y_i')}{\partial \theta_{it}} \right]$, and $Y_i' \sim f_{{\boldsymbol\theta}_i}(y)$, the baseline distribution.
\end{theorem}

\noindent\medskip
{\bf Proof of Theorem~\ref{thm:fisher.h.general}:}

We calculate the entries in the Fisher information matrix~\eqref{eq:fisher} one by one.  Note that matrix~\eqref{eq:fisher} is always symmetric. Then

\begin{eqnarray*}
\frac{\partial l}{\partial \boldsymbol{\gamma}} \cdot \frac{\partial l}{\partial \boldsymbol{\gamma}^{T}} &=& \sum_{i=1}^n {\mathbf A}_i {\mathbf A}_i^{T} {\mathbf 1}_{\{Y_i\neq 0\}} + \sum_{i\neq j} {\mathbf A}_i {\mathbf A}_j^{T} {\mathbf 1}_{\{Y_i\neq 0\}} {\mathbf 1}_{\{Y_j\neq 0\}}\\
& & -\ \sum_{i\neq j} {\mathbf A}_i {\mathbf K}_j^{T} {\mathbf 1}_{\{Y_i\neq 0\}} {\mathbf 1}_{\{Y_j = 0\}} - \sum_{i\neq j} {\mathbf K}_i {\mathbf A}_j^{T} {\mathbf 1}_{\{Y_i= 0\}} {\mathbf 1}_{\{Y_j\neq 0\}}\\
& & +\ \sum_{i=1}^n {\mathbf K}_i{\mathbf K}_i^{T} {\mathbf 1}_{\{Y_i= 0\}} + \sum_{i\neq j} {\mathbf K}_i {\mathbf K}_j^{T} {\mathbf 1}_{\{Y_i = 0\}} {\mathbf 1}_{\{Y_j = 0\}}
\end{eqnarray*}
Since $(1-P_i){\mathbf A}_i - P_i {\mathbf K}_i = 0$ for each $i=1, \ldots, n$, it can be verified that
\begin{eqnarray*} 
E\left(\frac{\partial l}{\partial \boldsymbol{\gamma}} \cdot \frac{\partial l}{\partial \boldsymbol{\gamma}^{T}}\right) &=& \left[\sum_{i=1}^n (1-P_i) {\mathbf A}_i  - \sum_{i=1}^n P_i {\mathbf K}_i \right] \cdot \left[\sum_{i=1}^n (1-P_i) {\mathbf A}_i - \sum_{i=1}^n P_i {\mathbf K}_i\right]^T\\
& & +\ \sum_{i=1}^n  P_i (1-P_i) ({\mathbf A}_i + {\mathbf K}_i)({\mathbf A}_i + {\mathbf K}_i)^T\\
&=&  \sum_{i=1}^n  P_i (1-P_i) ({\mathbf A}_i + {\mathbf K}_i)({\mathbf A}_i + {\mathbf K}_i)^T\\
&=&  \sum_{i=1}^n  \frac{1-\phi_i}{\phi_i}  {\mathbf A}_i {\mathbf A}_i^T\\
&=&  \sum_{i=1}^n  \frac{1}{\phi_i(1-\phi_i)}  {\mathbf H}_i {\mathbf H}_i^T
\end{eqnarray*}

\begin{eqnarray*}
\frac{\partial l}{\partial \boldsymbol{\gamma}} \cdot \frac{\partial l}{\partial \boldsymbol{\beta}_l^{T}} &=& -\sum_{i=1}^n {\mathbf A}_i {\mathbf C}_{il}^{T} h_{il}(Y_i) {\mathbf 1}_{\{Y_i\neq 0\}} - \sum_{i\neq j} {\mathbf A}_i {\mathbf C}_{jl}^{T} h_{jl}(Y_j) {\mathbf 1}_{\{Y_i\neq 0\}} {\mathbf 1}_{\{Y_j\neq 0\}}\\
& & -\ \sum_{i=1}^{n} {\mathbf A}_i {\mathbf T}_{il}^{T} {\mathbf 1}_{\{Y_i\neq 0\}} - \sum_{i\neq j} {\mathbf 
A}_i {\mathbf T}_{jl}^{T} {\mathbf 1}_{\{Y_i \neq 0\}} {\mathbf 1}_{\{Y_j\neq 0\}}\\
& & +\ \sum_{i\neq j} {\mathbf K}_i h_{jl}(Y_j) {\mathbf C}_{jl}^{T} {\mathbf 1}_{\{Y_i= 0\}}{\mathbf 1}_{\{Y_j \neq 0\}}  + \sum_{i\neq j} {\mathbf K}_i {\mathbf T}_{jl}^{T} {\mathbf 1}_{\{Y_i = 0\}} {\mathbf 1}_{\{Y_j \neq 0\}}
\end{eqnarray*}

Note that for hurdle models
\footnotesize
\begin{eqnarray*}
E\left[ h_{jl}(Y_j) {\mathbf 1}_{\{Y_j\neq 0\}}\right] &=& E\left( \frac{\partial \log f_{\boldsymbol\theta_j}(Y_j)}{\partial \theta_{jl}} {\mathbf 1}_{\{Y_j\neq 0\}} \right) \\
&=& \frac{1-\phi_j}{1-p_0({\boldsymbol\theta}_j)} E\left( \frac{\partial \log f_{\boldsymbol\theta_j}(Y_j')}{\partial \theta_{jl}} {\mathbf 1}_{\{Y_j'\neq 0\}} \right)\\
&=& \frac{1-\phi_j}{1-p_0({\boldsymbol\theta}_j)} E\left( \frac{\partial \log f_{\boldsymbol\theta_j}(Y_j')}{\partial \theta_{jl}}\right) - \frac{1-\phi_j}{1-p_0({\boldsymbol\theta}_j)} p_0({\boldsymbol\theta}_j) \frac{\partial \log p_0({\boldsymbol\theta_j})}{\partial \theta_{jl}}\\
&\triangleq& E_{jl}
\end{eqnarray*}
\normalsize
where $Y_j'$ follows the baseline distribution $f_{{\boldsymbol\theta}_j}(y)$.  Then
\footnotesize
\begin{eqnarray*}
& &	E\left(\frac{\partial l}{\partial \boldsymbol{\gamma}} \cdot \frac{\partial l}{\partial \boldsymbol{\beta}_l^{T}}\right)\\ &=& - \sum_{i=1}^n E_{il} {\mathbf A}_i{\mathbf C}_{il}^{T} - \sum_{i\neq j} (1-P_i) E_{jl} {\mathbf A}_i{\mathbf C}_{jl}^{T} - \sum_{i=1}^n (1-P_i)  {\mathbf A}_i{\mathbf T}_{il}^{T}\\ & & - \sum_{i\neq j} (1-P_i)(1-P_j) {\mathbf A}_{i} {\mathbf T}_{jl}^{T} + \sum_{i\neq j} P_i {\mathbf 
K}_{i}E_{jl}{\mathbf C}_{jl}^{T} +\sum_{i\neq j} P_i (1-P_j) {\mathbf K}_i{\mathbf T}_{jl}^{T}\\
&=& -\left[\sum_{i=1}^n (1-P_i) {\mathbf A}_i  \right]\cdot \left[\sum_{i=1}^n E_{il} {\mathbf C}_{il}^{T} \right] + \sum_{i=1}^n (1-P_i)E_{il} {\mathbf A}_i {\mathbf C}_{il}^{T}- \sum_{i=1}^n E_{il} {\mathbf A}_i {\mathbf C}_{il}^{T}  \\
& & -\left[\sum_{i=1}^n (1-P_i) {\mathbf A}_i  \right]\cdot \left[\sum_{i=1}^n (1-P_i) {\mathbf T}_{il}^{T}\right]+ \sum_{i=1}^n (1-P_i)^{2} {\mathbf A}_i {\mathbf T}_{il}^{T}-\sum_{i=1}^n (1-P_i) {\mathbf A}_i {\mathbf T}_{il}^{T}\\
& & + \left[\sum_{i=1}^n  P_i {\mathbf K}_i \right]\cdot \left[\sum_{i=1}^n E_{il}{\mathbf C}_{il}^{T}\right]- \sum_{i=1}^n P_{i} E_{il} {\mathbf 
K}_i {\mathbf C}_{il}^{T}\\
& & + \left[\sum_{i=1}^n P_i  {\mathbf K}_i \right]\cdot \left[\sum_{i=1}^n (1-P_i){\mathbf T}_{il}^{T}\right]- \sum_{i=1}^n P_{i}(1-P_i) {\mathbf K}_i {\mathbf T}_{il}^{T}\\
&=& \left[\sum_{i=1}^n P_{i}{\mathbf K}_i -  \sum_{i=1}^n (1-P_i) {\mathbf A}_i \right]\cdot \left[\sum_{i=1}^n E_{il}{\mathbf C}_{il}^{T} +\sum_{i=1}^n (1-P_{i}){\mathbf T}_{il}^{T}\right]\\
& & -\sum_{i=1}^n  P_i E_{il} {\mathbf A}_i  {\mathbf C}_{il}^{T}- \sum_{i=1}^n P_{i}(1-P_{i}){\mathbf A}_i{\mathbf T}_{il}^{T}\\
& & -\sum_{i=1}^n  P_i E_{il} {\mathbf K}_i  {\mathbf C}_{il}^{T}- \sum_{i=1}^n P_{i}(1-P_{i}){\mathbf K}_i{\mathbf T}_{il}^{T}\\
&=& -\sum_{i=1}^n  P_i E_{il} ({\mathbf A}_i+{\mathbf K}_i)  {\mathbf C}_{il}^{T} - \sum_{i=1}^n P_{i}(1-P_{i})({\mathbf A}_i+{\mathbf K}_i){\mathbf T}_{il}^{T}\\
&=& -\sum_{i=1}^n E_{il} {\mathbf A}_i {\mathbf C}_{il}^{T}- \sum_{i=1}^n (1-P_{i}){\mathbf A}_i{\mathbf T}_{il}^{T}
\end{eqnarray*}
\normalsize
since ${\mathbf A}_i=P_{i}({\mathbf A}_i+{\mathbf K}_i)$.  On the other hand, 
\begin{eqnarray*}
	E_{il} &=&  \frac{1-\phi_i}{1-p_0({\boldsymbol\theta}_i)} E\left( \frac{\partial \log f_{\boldsymbol\theta_i}(Y_i')}{\partial \theta_{il}}\right) - \frac{1-\phi_i}{1-p_0({\boldsymbol\theta}_i)} p_0({\boldsymbol\theta}_i) \frac{\partial \log p_0({\boldsymbol\theta_i})}{\partial \theta_{il}}\\
	{\mathbf T}_{il} &=& \frac{p_0({\boldsymbol\theta}_i)}{1- p_0({\boldsymbol\theta}_i)} \cdot \frac{\partial \log p_0({\boldsymbol\theta}_i)}{\partial \theta_{il}}\cdot  {\mathbf C}_{il} 
\end{eqnarray*}
Then
\footnotesize
\[
E\left(\frac{\partial l}{\partial \boldsymbol{\gamma}} \cdot \frac{\partial l}{\partial \boldsymbol{\beta_l}^{T}}\right)= -\sum_{i=1}^n \frac{1-\phi_i}{1-p_0({\boldsymbol\theta}_i)}E\left[\frac{\partial \log f_{\theta_i}(Y_i')}{\partial \theta_{il}}\right]  {\mathbf A}_{i} {\mathbf C}_{il}^{T} =  -\sum_{i=1}^n \frac{1}{1-p_0({\boldsymbol\theta}_i)}E\left[\frac{\partial \log f_{\theta_i}(Y_i')}{\partial \theta_{il}}\right]  {\mathbf H}_{i} {\mathbf C}_{il}^{T}
\]
\normalsize
where $Y_i'$ follows the baseline distribution $f_{{\boldsymbol\theta}_i}(y)$.
\footnotesize
\begin{eqnarray*}
	\frac{\partial l}{\partial {\boldsymbol\beta}_s} \cdot \frac{\partial l}{\partial {\boldsymbol\beta}_t^{T}} &=& \sum_{i=1}^n h_{is}(Y_{i})h_{it}(Y_{i}){\mathbf C}_{is} {\mathbf C}_{it}^T {\mathbf 1}_{\{Y_i\neq 0\}} +
	\sum_{i\neq j}h_{is}(Y_{i}) h_{jt}(Y_{j}) {\mathbf C}_{is} {\mathbf C}_{jt}^T {\mathbf 1}_{\{Y_i\neq 0\}}{\mathbf 1}_{\{Y_j\neq 0\}}\\
	& & +
	\sum_{i=1}^{n} h_{is}(Y_{i}){\mathbf C}_{is} {\mathbf T}_{it}^{T}  {\mathbf 1}_{\{Y_i\neq 0\}}
	+
	\sum_{i\neq j} h_{is}(Y_{i}){\mathbf C}_{is} {\mathbf T}_{jt}^{T}  {\mathbf 1}_{\{Y_i\neq 0\}}{\mathbf 1}_{\{Y_j\neq 0\}}\\ 
	& & +
	\sum_{i=1}^{n} h_{it}(Y_i) {\mathbf T}_{is}  {\mathbf C}_{it}^{T} {\mathbf 1}_{\{Y_i\neq 0\}}
	+\sum_{i\neq j} h_{it}(Y_i) {\mathbf T}_{js}  {\mathbf C}_{it}^{T} {\mathbf 1}_{\{Y_i\neq 0\}}{\mathbf 1}_{\{Y_j\neq 0\}}\\
	& & +
	\sum_{i=1}^n {\mathbf T}_{is} {\mathbf T}_{it}^{T} {\mathbf 1}_{\{Y_i\neq 0\}}
	+\sum_{i\neq j}{\mathbf T}_{is} {\mathbf T}_{jt}^{T}{\mathbf 1}_{\{Y_i\neq 0\}} {\mathbf 1}_{\{Y_j\neq 0\}}
\end{eqnarray*}
\normalsize

Recall that $E_{is} = E\left[h_{is}(Y_{i}){\mathbf 1}_{\{Y_i\neq 0\}}\right]$. Denote $E_{ist} = E\left[h_{is}(Y_{i})h_{it}(Y_{i}){\mathbf 1}_{\{Y_i\neq 0\}}\right]$. Then
\footnotesize
\begin{eqnarray*}
	E\left(\frac{\partial l}{\partial {\boldsymbol\beta}_s} \cdot \frac{\partial l}{\partial {\boldsymbol\beta}_t^{T}}\right)
	&=& \sum_{i=1}^n E_{ist} {\mathbf C}_{is} {\mathbf C}_{it}^T +	\sum_{i\neq j} E_{is} E_{jt} {\mathbf C}_{is} {\mathbf C}_{jt}^T \\
	& & +\sum_{i=1}^n E_{is} {\mathbf C}_{is} {\mathbf T}_{it}^T +	\sum_{i\neq j} (1-P_j) E_{is} {\mathbf C}_{is} {\mathbf T}_{jt}^T \\
	& & +
	\sum_{i=1}^{n} E_{it} {\mathbf T}_{is} {\mathbf C}_{it}^{T} +
	\sum_{i\neq j} (1-P_j) E_{it} {\mathbf T}_{js} {\mathbf C}_{it}^{T}\\
	& & +
	\sum_{i=1}^n (1-P_{i}){\mathbf T}_{is} {\mathbf T}_{it}^{T}
	+\sum_{i\neq j}(1-P_{i})(1-P_{j}){\mathbf T}_{is} {\mathbf T}_{jt}^{T}\\
	&=&  \sum_{i=1}^n E_{ist}  {\mathbf C}_{is}{\mathbf C}_{it}^{T}  +\left[\sum_{i=1}^n E_{is}{\mathbf C}_{is}\right] \left[\sum_{i=1}^n E_{it}{\mathbf C}_{it}\right]^{T} - \sum_{i=1}^n E_{is}E_{it}{\mathbf C}_{is}{\mathbf C}_{it}^{T}\\
	& &+ \sum_{i=1}^n E_{is}  {\mathbf C}_{is}{\mathbf T}_{it}^{T}  +\left[\sum_{i=1}^n E_{is}{\mathbf C}_{is}\right] \left[\sum_{i=1}^n (1-P_{i}){\mathbf T}_{it}\right]^{T}-\sum_{i=1}^n (1-P_{i})E_{is}{\mathbf C}_{is}{\mathbf T}_{it}^{T}\\
	& & +\sum_{i=1}^n E_{it}  {\mathbf T}_{is}{\mathbf C}_{it}^{T}  + \left[\sum_{i=1}^n (1-P_{i}){\mathbf T}_{is}\right] \left[\sum_{i=1}^n E_{it}{\mathbf C}_{it}\right]^{T}\\
	& &-\sum_{i=1}^n (1-P_{i})E_{it}{\mathbf T}_{is}{\mathbf C}_{it}^{T} + \sum_{i=1}^n (1-P_{i}){\mathbf T}_{is} {\mathbf T}_{it}^{T}\\
	& & + \left[\sum_{i=1}^n (1-P_i)  {\mathbf T}_{is} \right]\cdot \left[\sum_{i=1}^n (1-P_i){\mathbf T}_{it}\right]^{T}- \sum_{i=1}^n (1-P_i)^2 {\mathbf T}_{is} {\mathbf T}_{it}^{T}\\
	&=& \left[\sum_{i=1}^n E_{is}{\mathbf C}_{is} + \sum_{i=1}^n (1-P_i)  {\mathbf T}_{is}\right] \left[\sum_{i=1}^n E_{it}{\mathbf C}_{it} + \sum_{i=1}^n (1-P_i)  {\mathbf T}_{it} \right]^{T}\\
	& & + \sum_{i=1}^n E_{ist}  {\mathbf C}_{is}{\mathbf C}_{it}^{T} - \sum_{i=1}^n E_{is}E_{it}{\mathbf C}_{is}{\mathbf C}_{it}^{T}+\sum_{i=1}^n P_{i} E_{is}C_{is}{\mathbf T}_{it}^{T}\\
	& & + \sum_{i=1}^n P_{i}E_{it}{\mathbf T}_{is}{\mathbf C}_{it}^{T} + \sum_{i=1}^n P_{i} (1-P_i) {\mathbf T}_{is} {\mathbf T}_{it}^{T} 
\end{eqnarray*}
\normalsize
Denote $e_{is} = E\left[ \partial \log f_{\boldsymbol\theta_i}(Y_i')/\partial \theta_{is}\right]$ and
\[
e_{ist} = E\left[ \frac{\partial \log f_{\boldsymbol\theta_i}(Y_i')}{\partial \theta_{is}} \cdot \frac{\partial \log f_{\boldsymbol\theta_i}(Y_i')}{\partial \theta_{it}} \right]
\]
It can be verified that 
\begin{eqnarray*}
E_{ij} &=& \frac{1-\phi_i}{1-p_0(\boldsymbol\theta_i)} \left[ e_{ij} - p_0(\boldsymbol\theta_i) \cdot \frac{\partial \log p_0(\boldsymbol\theta_i)}{\partial \theta_{ij}}\right]\\
E_{ist} &=& \frac{1-\phi_i}{1-p_0(\boldsymbol\theta_i)} \left[e_{ist} -  p_0(\boldsymbol\theta_i) \cdot \frac{\partial \log p_0(\boldsymbol\theta_i)}{\partial \theta_{is}} \cdot \frac{\partial \log p_0(\boldsymbol\theta_i)}{\partial \theta_{it}}\right]
\end{eqnarray*} 

Recall that
\[
{\mathbf T}_{is} = \frac{ p_0({\boldsymbol\theta}_i)}{1-p_0({\boldsymbol\theta}_i)} \cdot \frac{\partial \log p_0({\boldsymbol\theta}_i)}{\partial \theta_{is}} {\mathbf C}_{is}
\]
It can be verified that $E_{is}{\mathbf C}_{is} + (1-P_i)  {\mathbf T}_{is} = \frac{1-\phi_i}{1-p_0(\boldsymbol\theta_i)} e_{is}{\mathbf C}_{is}$ and 
\footnotesize
\begin{eqnarray*}
& &  E_{ist}  {\mathbf C}_{is}{\mathbf C}_{it}^{T} -  E_{is}E_{it}{\mathbf C}_{is}{\mathbf C}_{it}^{T}+ P_{i} E_{is}C_{is}{\mathbf T}_{it}^{T}
	+  P_{i}E_{it}{\mathbf T}_{is}{\mathbf C}_{it}^{T} + P_{i} (1-P_i) {\mathbf T}_{is} {\mathbf T}_{it}^{T}\\
&=& \frac{(1-\phi_i) p_0(\boldsymbol\theta_i)}{\left[1-p_0(\boldsymbol\theta_i)\right]^{2}} \left[ e_{is} \frac{\partial \log p_0({\boldsymbol\theta}_i)}{\partial \theta_{it}} + e_{it} \frac{\partial \log p_0({\boldsymbol\theta}_i)}{\partial \theta_{is}} - \frac{\partial \log p_0({\boldsymbol\theta}_i)}{\partial \theta_{is}}\cdot \frac{\partial \log p_0({\boldsymbol\theta}_i)}{\partial \theta_{it}}\right] {\mathbf C}_{is} {\mathbf C}_{it}^T\\
&+&  \frac{1-\phi_i}{1-p_0(\boldsymbol\theta_i)}e_{ist}{\mathbf C}_{is} {\mathbf C}_{it}^T - \left[ \frac{1-\phi_i}{1-p_0(\boldsymbol\theta_i)} \right]^{2}e_{is}e_{it}{\mathbf C}_{is} {\mathbf C}_{it}^T
\end{eqnarray*}
\normalsize
Therefore we obtain the simplified formula:
\begin{eqnarray*}
E\left(\frac{\partial l}{\partial {\boldsymbol\beta}_s} \cdot \frac{\partial l}{\partial {\boldsymbol\beta}_t^{T}}\right) &=& \left[\sum_{i=1}^n \frac{1-\phi_i}{1-p_0(\boldsymbol\theta_i)} e_{is} {\mathbf C}_{is}\right] \cdot \left[\sum_{i=1}^n \frac{1-\phi_i}{1-p_0(\boldsymbol\theta_i)} e_{it} {\mathbf C}_{it}\right]^T\\
&-& \sum_{i=1}^n  \left[ \frac{1-\phi_i}{1-p_0(\boldsymbol\theta_i)} \right]^{2}e_{is}e_{it}{\mathbf C}_{is} {\mathbf C}_{it}^T\\
	&+& \sum_{i=1}^n  \frac{(1-\phi_i)p_0(\boldsymbol\theta_i)}{\left[1-p_0(\boldsymbol\theta_i)\right]^{2}}  \left[ e_{is} \frac{\partial \log p_0({\boldsymbol\theta}_i)}{\partial \theta_{it}} + e_{it} \frac{\partial \log p_0({\boldsymbol\theta}_i)}{\partial \theta_{is}}\right.\\
    &-& \left. \frac{\partial \log p_0({\boldsymbol\theta}_i)}{\partial \theta_{is}} \frac{\partial \log p_0({\boldsymbol\theta}_i)}{\partial \theta_{it}}\right] {\mathbf C}_{is} {\mathbf C}_{it}^T\\
&+& \sum_{i=1}^n  \frac{1-\phi_i}{1-p_0(\boldsymbol\theta_i)}e_{ist}{\mathbf C}_{is} {\mathbf C}_{it}^T 
\end{eqnarray*}

Note that there is no ${\mathbf T}_{is}$ in the simplified formula and $s=t$ is allowed in the above formula. 
\hfill{$\Box$}

\noindent\medskip
{\bf Proof of Theorem~\ref{thm:fisher.h}:}
Under regularity conditions, $e_{is} = 0$ for $i=1, \ldots, n$ and $s=1, \ldots, b$. Then the formulas in Theorem~\ref{thm:fisher.h.general} are simplified, including
\footnotesize
\begin{eqnarray*}
E\left(\frac{\partial l}{\partial {\boldsymbol\beta}_s} \cdot \frac{\partial l}{\partial {\boldsymbol\beta}_t^{T}}\right) &=&  \sum_{i=1}^n  \frac{1-\phi_i}{1-p_0(\boldsymbol\theta_i)}e_{ist}{\mathbf C}_{is} {\mathbf C}_{it}^T - \sum_{i=1}^n  \frac{(1-\phi_i)p_0(\boldsymbol\theta_i)}{\left[1-p_0(\boldsymbol\theta_i)\right]^{2}}  \frac{\partial \log p_0({\boldsymbol\theta}_i)}{\partial \theta_{is}} \frac{\partial \log p_0({\boldsymbol\theta}_i)}{\partial \theta_{it}} {\mathbf C}_{is} {\mathbf C}_{it}^T\\
&=& \sum_{i=1}^n  \frac{1-\phi_i}{1-p_0(\boldsymbol\theta_i)}\left[e_{ist} -   \frac{p_0(\boldsymbol\theta_i)}{1-p_0(\boldsymbol\theta_i)}  \frac{\partial \log p_0({\boldsymbol\theta}_i)}{\partial \theta_{is}} \frac{\partial \log p_0({\boldsymbol\theta}_i)}{\partial \theta_{it}}\right] {\mathbf C}_{is} {\mathbf C}_{it}^T
\end{eqnarray*}
\normalsize
\hfill{$\Box$}

\medskip\noindent
{\bf Proof of Lemma~\ref{lem:zirm_dl_dpi}:}
For zero-inflated regression models, 
\begin{eqnarray*}
l(\boldsymbol\pi)
&=& \sum_{i=1}^n \log (1-\phi_i) {\mathbf 1}_{\{Y_i\neq 0\}} + \sum_{i=1}^n \log f_{\boldsymbol\theta_i}(Y_i) {\mathbf 1}_{\{Y_i\neq 0\}}\\ 
& & +\ \sum_{i=1}^n\log \left[\phi_i + (1-\phi_i) p_0({\boldsymbol\theta}_i)\right] {\mathbf 1}_{\{Y_i= 0\}}
\end{eqnarray*}

In order to simplify the notations, we let
\begin{eqnarray*}
P_i &=& P(Y_i=0) = \phi_i + (1-\phi_i) p_0({\boldsymbol\theta}_i)\\
1 - P_i &=& P(Y_i \neq 0) = (1-\phi_i) [1- p_0({\boldsymbol\theta}_i)]\\
{\mathbf H}_i &=& (g^{-1})'({\mathbf G}_i^T \boldsymbol\gamma) {\mathbf G}_i\\
{\mathbf A}_i &=& \frac{1}{1-\phi_i}\cdot (g^{-1})'({\mathbf G}_i^T \boldsymbol\gamma) {\mathbf G}_i = \frac{1}{1-\phi_i} {\mathbf H}_i\> \in \mathbb{R}^s\\
{\mathbf B}_i &=& \frac{1-p_0({\boldsymbol\theta}_i)}{\phi_i + (1-\phi_i) p_0({\boldsymbol\theta}_i)}  {\mathbf H}_i	\> \in \mathbb{R}^s\\
h_{ij}(Y_i) &=& \frac{\partial \log f_{\boldsymbol\theta_i}(Y_i)}{\partial \theta_{ij}}  \in \mathbb{R}\\
{\mathbf C}_{ij} &=& (h_j^{-1})'({\mathbf B}_{ij}^T\boldsymbol\beta_j) {\mathbf B}_{ij}  \in \mathbb{R}^{t_j}\\
{\mathbf D}_{ij} &=& \frac{(1-\phi_i) p_0({\boldsymbol\theta}_i)}{\phi_i + (1-\phi_i) p_0({\boldsymbol\theta}_i)} \cdot \frac{\partial \log p_0({\boldsymbol\theta}_i)}{\partial \theta_{ij}}\cdot  {\mathbf C}_{ij} \in \mathbb{R}^{t_j}
\end{eqnarray*}

Then it can be verified that
\begin{eqnarray*}
\frac{\partial l}{\partial \boldsymbol\gamma} &=& 
-\sum_{i=1}^n {\mathbf A}_i {\mathbf 1}_{\{Y_i\neq 0\}} + \sum_{i=1}^n {\mathbf B}_i {\mathbf 1}_{\{Y_i= 0\}}\\
\frac{\partial l}{\partial \boldsymbol\beta_j} &=& 
\sum_{i=1}^n h_{ij}(Y_i) {\mathbf C}_{ij} {\mathbf 1}_{\{Y_i\neq 0\}} + \sum_{i=1}^n {\mathbf D}_{ij} {\mathbf 1}_{\{Y_i= 0\}}\\
E\left(\frac{\partial l}{\partial \boldsymbol\gamma}\right) &=& -\sum_{i=1}^n {\mathbf A}_i (1 - P_i) + \sum_{i=1}^n {\mathbf B}_i P_i\ =\ 0\\
E\left(\frac{\partial l}{\partial \boldsymbol\beta_j}\right) &=&
\sum_{i=1}^n {\mathbf C}_{ij} E\left[h_{ij}(Y_i)  {\mathbf 1}_{\{Y_i\neq 0\}}\right] + \sum_{i=1}^n {\mathbf D}_{ij} P_i\\ 
&=& \sum_{i=1}^n {\mathbf C}_{ij} \left\{ E\left[\frac{\partial \log f_{\boldsymbol\theta_i}(Y_i)}{\partial \theta_{ij}} {\mathbf 1}_{\{Y_i\neq 0\}}\right] + \frac{\partial \log p_0({\boldsymbol\theta}_i)}{\partial \theta_{ij}} (1 - \phi_i) p_0({\boldsymbol\theta}_i) \right\} \\
&=& \sum_{i=1}^n {\mathbf C}_{ij} (1 - \phi_i) \left\{ E\left[\frac{\partial \log f_{\boldsymbol\theta_i}(Y_i')}{\partial \theta_{ij}} {\mathbf 1}_{\{Y_i'\neq 0\}}\right] + \frac{\partial \log p_0({\boldsymbol\theta}_i)}{\partial \theta_{ij}}  p_0({\boldsymbol\theta}_i) \right\}\\
&=& \sum_{i=1}^n {\mathbf C}_{ij} (1 - \phi_i) E\left[\frac{\partial \log f_{\boldsymbol\theta_i}(Y_i')}{\partial \theta_{ij}}\right]   
\end{eqnarray*}	
where $Y_i' \sim f_{\boldsymbol\theta_i}(y)$, a baseline distribution. Note that if $E\left[\partial \log f_{\boldsymbol\theta_i}(Y_i')/\partial \theta_{ij}\right] = 0$ for $i=1, \ldots, n$, then $E\left(\partial l/\partial \boldsymbol\beta_j\right)$ $= 0$ for $j=1, \ldots, b$. 
\hfill{$\Box$}

\noindent\medskip
Instead of proving Theorem~\ref{thm:fisher} directly, we derive a theorem as below for more general situations.

\begin{theorem}\label{thm:fisher.general}
Suppose the log-likelihood function $l$ is differentiable. Then the Fisher information matrix~\eqref{eq:fisher} of the zero-inflated regression model~\eqref{eq:zi_prob_model}$+$\eqref{eq:ZARM} is given by 
\footnotesize
\begin{eqnarray*}
E\left(\frac{\partial l}{\partial \boldsymbol{\gamma}} \cdot \frac{\partial l}{\partial \boldsymbol{\gamma}^{T}}\right) 
&=&
\sum_{i=1}^n  \frac{1 - p_0({\boldsymbol\theta}_i)}{(1-\phi_i)\left[\phi_i + (1-\phi_i) p_0({\boldsymbol\theta}_i)\right]}   {\mathbf H}_i {\mathbf H}_i^T\\
E\left(\frac{\partial l}{\partial \boldsymbol{\gamma}} \cdot \frac{\partial l}{\partial \boldsymbol{\beta_l}^{T}}\right)
&=& 
\sum_{i=1}^n \left\lbrace  \frac{p_0({\boldsymbol\theta}_i)}{\phi_i + (1-\phi_i) p_0({\boldsymbol\theta}_i)} \cdot \frac{\partial \log p_0({\boldsymbol\theta}_i)}{\partial \theta_{il}} -E\left[\frac{\partial \log f_{\theta_i}(Y_i')}{\partial \theta_{il}}\right]  \right\rbrace {\mathbf H}_{i} {\mathbf C}_{il}^{T}\\
E\left(\frac{\partial l}{\partial {\boldsymbol\beta}_s} \cdot \frac{\partial l}{\partial {\boldsymbol\beta}_t^{T}}\right) &=& \left[\sum_{i=1}^n (1-\phi_i) e_{is} {\mathbf C}_{is}\right] \cdot \left[\sum_{i=1}^n (1-\phi_i) e_{it} {\mathbf C}_{it}\right]^T\\
	& - & \sum_{i=1}^n (1-\phi_i)^2 e_{is} e_{it} {\mathbf C}_{is} {\mathbf C}_{it}^T + \sum_{i=1}^n (1-\phi_i) e_{ist} {\mathbf C}_{is} {\mathbf C}_{it}^T\\
	& - & \sum_{i=1}^n \frac{\phi_i (1-\phi_i) p_0({\boldsymbol\theta}_i)}{\phi_i + (1-\phi_i) p_0({\boldsymbol\theta}_i)} \cdot \frac{\partial \log p_0({\boldsymbol\theta}_i)}{\partial \theta_{is}} \cdot \frac{\partial \log p_0({\boldsymbol\theta}_i)}{\partial \theta_{it}} {\mathbf C}_{is} {\mathbf C}_{it}^T
\end{eqnarray*}	
\normalsize
where ${\mathbf H}_i = (g^{-1})'({\mathbf G}_i^T \boldsymbol\gamma) {\mathbf G}_i  \in \mathbb{R}^s$, ${\mathbf C}_{ij} = (h_j^{-1})'({\mathbf B}_{ij}^T {\boldsymbol\beta}_j) {\mathbf B}_{ij}  \in \mathbb{R}^{t_j}$, $e_{is} = E\left[ \frac{\partial \log f_{\boldsymbol\theta_i}(Y_i')}{\partial \theta_{is}}\right]$, $e_{ist} = E\left[ \frac{\partial \log f_{\boldsymbol\theta_i}(Y_i')}{\partial \theta_{is}} \cdot\right.$ $\left. \frac{\partial \log f_{\boldsymbol\theta_i}(Y_i')}{\partial \theta_{it}} \right]$, and $Y_i' \sim f_{{\boldsymbol\theta}_i}(y)$, the baseline distribution.
\end{theorem}

\noindent\medskip
{\bf Proof of Theorem~\ref{thm:fisher.general}:}
We calculate the entries in \eqref{eq:fisher} one by one. Note that matrix~\eqref{eq:fisher} is always symmetric. 


\begin{eqnarray*}
\frac{\partial l}{\partial \boldsymbol{\gamma}} \cdot \frac{\partial l}{\partial \boldsymbol{\gamma}^{T}} &=& \sum_{i=1}^n {\mathbf A}_i {\mathbf A}_i^{T} {\mathbf 1}_{\{Y_i\neq 0\}} + \sum_{i\neq j} {\mathbf A}_i {\mathbf A}_j^{T} {\mathbf 1}_{\{Y_i\neq 0\}} {\mathbf 1}_{\{Y_j\neq 0\}}\\
& & -\ \sum_{i\neq j} {\mathbf A}_i {\mathbf B}_j^{T} {\mathbf 1}_{\{Y_i\neq 0\}} {\mathbf 1}_{\{Y_j = 0\}} - \sum_{i\neq j} {\mathbf B}_i {\mathbf A}_j^{T} {\mathbf 1}_{\{Y_i= 0\}} {\mathbf 1}_{\{Y_j\neq 0\}}\\
& & +\ \sum_{i=1}^n {\mathbf B}_i{\mathbf B}_i^{T} {\mathbf 1}_{\{Y_i= 0\}} + \sum_{i\neq j} {\mathbf B}_i {\mathbf B}_j^{T} {\mathbf 1}_{\{Y_i = 0\}} {\mathbf 1}_{\{Y_j = 0\}}
\end{eqnarray*}
\footnotesize
\begin{eqnarray*} 
E\left(\frac{\partial l}{\partial \boldsymbol{\gamma}} \cdot \frac{\partial l}{\partial \boldsymbol{\gamma}^{T}}\right) &=&  \sum_{i=1}^n {\mathbf A}_i {\mathbf A}_i^{T} (1-P_i) + \sum_{i\neq j} {\mathbf A}_i {\mathbf A}_j^{T} (1-P_i)(1-P_j)\\
& & -\ \sum_{i\neq j} {\mathbf A}_i {\mathbf B}_j^{T} (1-P_i)P_{j} - \sum_{i\neq j} {\mathbf B}_i {\mathbf A}_j^{T} P_i(1-P_j)\\
& & +\ \sum_{i=1}^n {\mathbf B}_i{\mathbf B}_i^{T} P_{i} + \sum_{i\neq j} {\mathbf B}_i {\mathbf B}_j^{T} P_{i}P_{j}\\
&=&\left[\sum_{i=1}^n {\mathbf A}_i (1-P_i)  \right]\cdot \left[\sum_{i=1}^n {\mathbf A}_i (1-P_i)  \right]^{T} + \sum_{i=1}^n {\mathbf A}_i {\mathbf A}_i^{T}P_{i}(1-P_i)\\
& & + \left[\sum_{i=1}^n {\mathbf B}_{i} P_i \right]\cdot \left[\sum_{i=1}^n {\mathbf B}_{i} P_i \right]^{T}+ \sum_{i=1}^n {\mathbf B}_i {\mathbf B}_{i}^{T} P_{i} (1-P_{i}) \\
& & -\left[\sum_{i=1}^n {\mathbf A}_i  (1-P_i) \right]\cdot \left[\sum_{i=1}^n  {\mathbf B}_{i} P_i\right]^{T}+ \sum_{i=1}^n{\mathbf A}_i {\mathbf B}_{i}^{T} P_{i}(1-P_i) \\
& & - \left[\sum_{i=1}^n {\mathbf B}_{i} P_i \right]\cdot \left[\sum_{i=1}^n {\mathbf A}_{i} (1-P_i) \right]^{T}+ \sum_{i=1}^n {\mathbf B}_i {\mathbf A}_{i}^{T} P_{i} (1-P_{i})
\end{eqnarray*}
\normalsize

Since $(1-P_i){\mathbf A}_i - P_i {\mathbf B}_i = 0$ for each $i=1, \ldots, n$, it can be verified that
\begin{eqnarray*} 
E\left(\frac{\partial l}{\partial \boldsymbol{\gamma}} \cdot \frac{\partial l}{\partial \boldsymbol{\gamma}^{T}}\right) &=& \left[\sum_{i=1}^n (1-P_i) {\mathbf A}_i  - \sum_{i=1}^n P_i {\mathbf B}_i \right] \cdot \left[\sum_{i=1}^n (1-P_i) {\mathbf A}_i - \sum_{i=1}^n P_i {\mathbf B}_i\right]^T\\
& & +\ \sum_{i=1}^n  P_i (1-P_i) ({\mathbf A}_i + {\mathbf B}_i)({\mathbf A}_i + {\mathbf B}_i)^T\\
&=&  \sum_{i=1}^n  P_i (1-P_i) ({\mathbf A}_i + {\mathbf B}_i)({\mathbf A}_i + {\mathbf B}_i)^T\\
&=&  \sum_{i=1}^n  \frac{1-P_i}{P_i}  {\mathbf A}_i {\mathbf A}_i^T\\
&=& \sum_{i=1}^n  \frac{1 - p_0({\boldsymbol\theta}_i)}{(1-\phi_i)\left[\phi_i + (1-\phi_i) p_0({\boldsymbol\theta}_i)\right]}   {\mathbf H}_i {\mathbf H}_i^T
\end{eqnarray*}

\begin{eqnarray*}
\frac{\partial l}{\partial \boldsymbol{\gamma}} \cdot \frac{\partial l}{\partial \boldsymbol{\beta}_l^{T}} &=& -\sum_{i=1}^n {\mathbf A}_i {\mathbf C}_{il}^{T} h_{il}(Y_i) {\mathbf 1}_{\{Y_i\neq 0\}} - \sum_{i\neq j} {\mathbf A}_i {\mathbf C}_{jl}^{T} h_{jl}(Y_j) {\mathbf 1}_{\{Y_i\neq 0\}} {\mathbf 1}_{\{Y_j\neq 0\}}\\
& & -\ \sum_{i\neq j} {\mathbf A}_i {\mathbf D}_{jl}^{T} {\mathbf 1}_{\{Y_i\neq 0\}} {\mathbf 1}_{\{Y_j = 0\}} + \sum_{i\neq j} {\mathbf B}_i {\mathbf C}_{jl}^{T} h_{jl}(Y_j) {\mathbf 1}_{\{Y_i= 0\}} {\mathbf 1}_{\{Y_j\neq 0\}}\\
& & +\ \sum_{i=1}^n {\mathbf B}_i{\mathbf D}_{il}^{T} {\mathbf 1}_{\{Y_i= 0\}} + \sum_{i\neq j} {\mathbf B}_i {\mathbf D}_{jl}^{T} {\mathbf 1}_{\{Y_i = 0\}} {\mathbf 1}_{\{Y_j = 0\}}
\end{eqnarray*}

Note that for zero-inflated models
\begin{eqnarray*}
E\left[ h_{jl}(Y_j) {\mathbf 1}_{\{Y_j\neq 0\}}\right] &=& E\left( \frac{\partial \log f_{\boldsymbol\theta_j}(Y_j)}{\partial \theta_{jl}} {\mathbf 1}_{\{Y_j\neq 0\}} \right) \\
&=& (1-\phi_j) E\left( \frac{\partial \log f_{\boldsymbol\theta_j}(Y_j')}{\partial \theta_{jl}} {\mathbf 1}_{\{Y_j'\neq 0\}} \right)\\
&=& (1-\phi_j) E\left( \frac{\partial \log f_{\boldsymbol\theta_j}(Y_j')}{\partial \theta_{jl}}\right) - (1-\phi_j) p_0({\boldsymbol\theta}_j) \frac{\partial \log p_0({\boldsymbol\theta_j})}{\partial \theta_{jl}}\\
&\triangleq& E_{jl}
\end{eqnarray*}

where $Y_j'$ follows the baseline distribution $f_{{\boldsymbol\theta}_j}(y)$.  Then
\footnotesize
\begin{eqnarray*}
& &	E\left(\frac{\partial l}{\partial \boldsymbol{\gamma}} \cdot \frac{\partial l}{\partial \boldsymbol{\beta}_l^{T}}\right)\\ &=& - \sum_{i=1}^n E_{il} {\mathbf A}_i{\mathbf C}_{il}^{T} - \sum_{i\neq j} (1-P_i) E_{jl} {\mathbf A}_i{\mathbf C}_{jl}^{T} - \sum_{i\neq j} (1-P_i) P_j {\mathbf A}_i{\mathbf D}_{jl}^{T}\\ & & + \sum_{i\neq j} P_{i} E_{jl} {\mathbf B}_{i} {\mathbf C}_{jl}^{T} + \sum_{i=1}^n P_i {\mathbf B}_{i}{\mathbf D}_{il}^{T} +\sum_{i\neq j} P_i P_j {\mathbf B}_i{\mathbf D}_{jl}^{T}\\
\end{eqnarray*}

\begin{eqnarray*}
&=& -\left[\sum_{i=1}^n (1-P_i) {\mathbf A}_i  \right]\cdot \left[\sum_{i=1}^n E_{il} {\mathbf C}_{il}^{T} \right] + \sum_{i=1}^n (1-P_i)E_{il} {\mathbf A}_i {\mathbf C}_{il}^{T}- \sum_{i=1}^n E_{il} {\mathbf A}_i {\mathbf C}_{il}^{T}  \\
& & -\left[\sum_{i=1}^n (1-P_i) {\mathbf A}_i  \right]\cdot \left[\sum_{i=1}^n P_i {\mathbf D}_{il}^{T}\right]+ \sum_{i=1}^n P_{i}(1-P_i) {\mathbf A}_i {\mathbf D}_{il}^{T}\\
& & + \left[\sum_{i=1}^n  P_i {\mathbf B}_i \right]\cdot \left[\sum_{i=1}^n E_{il}{\mathbf C}_{il}^{T}\right]- \sum_{i=1}^n P_{i} E_{il} {\mathbf B}_i {\mathbf C}_{il}^{T}\\
& & +\sum_{i=1}^n P_{i} {\mathbf B}_i {\mathbf D}_{il}^{T} + \left[\sum_{i=1}^n P_i  {\mathbf B}_i \right]\cdot \left[\sum_{i=1}^n P_i{\mathbf D}_{il}^{T}\right]- \sum_{i=1}^n P_{i}^{2} {\mathbf B}_i {\mathbf D}_{il}^{T}\\
&=& \left[\sum_{i=1}^n P_{i}{\mathbf B}_i -  \sum_{i=1}^n (1-P_i) {\mathbf A}_i \right]\cdot \left[\sum_{i=1}^n E_{il}{\mathbf C}_{il}^{T} +\sum_{i=1}^n P_{i}{\mathbf D}_{il}^{T}\right]\\
& & -\sum_{i=1}^n  P_i E_{il} {\mathbf A}_i  {\mathbf C}_{il}^{T}+ \sum_{i=1}^n P_{i}(1-P_{i}){\mathbf A}_i{\mathbf D}_{il}^{T}\\
& & -\sum_{i=1}^n  P_i E_{il} {\mathbf B}_i  {\mathbf C}_{il}^{T}+ \sum_{i=1}^n P_{i}(1-P_{i}){\mathbf B}_i{\mathbf D}_{il}^{T}\\
&=& -\sum_{i=1}^n  P_i E_{il} ({\mathbf A}_i+{\mathbf B}_i)  {\mathbf C}_{il}^{T} + \sum_{i=1}^n P_{i}(1-P_{i})({\mathbf A}_i+{\mathbf B}_i){\mathbf D}_{il}^{T}\\
&=& -\sum_{i=1}^n E_{il} {\mathbf A}_i {\mathbf C}_{il}^{T}+ \sum_{i=1}^n (1-P_{i}){\mathbf A}_i{\mathbf D}_{il}^{T}
\end{eqnarray*}
\normalsize
since ${\mathbf A}_i=P_{i}({\mathbf A}_i+{\mathbf B}_i)$.  On the other hand, 
\begin{eqnarray*}
	E_{il} &=& (1-\phi_i) E\left( \frac{\partial \log f_{\boldsymbol\theta_i}(Y_i')}{\partial \theta_{il}}\right) - (1-\phi_i) p_0({\boldsymbol\theta}_i) \frac{\partial \log p_0({\boldsymbol\theta_i})}{\partial \theta_{il}}\\
	{\mathbf A}_i &=& \frac{1}{1-\phi_i} {\mathbf H}_i\\
	{\mathbf D}_{il} &=& \frac{(1-\phi_i) p_0({\boldsymbol\theta}_i)}{\phi_i + (1-\phi_i) p_0({\boldsymbol\theta}_i)} \cdot \frac{\partial \log p_0({\boldsymbol\theta}_i)}{\partial \theta_{il}} {\mathbf C}_{il}
\end{eqnarray*}
Then
\[
E\left(\frac{\partial l}{\partial \boldsymbol{\gamma}} \cdot \frac{\partial l}{\partial \boldsymbol{\beta_l}^{T}}\right)= \sum_{i=1}^n \left\lbrace  \frac{p_0({\boldsymbol\theta}_i)}{\phi_i + (1-\phi_i) p_0({\boldsymbol\theta}_i)} \cdot \frac{\partial \log p_0({\boldsymbol\theta}_i)}{\partial \theta_{il}} -E\left[\frac{\partial \log f_{\theta_i}(Y_i')}{\partial \theta_{il}}\right]  \right\rbrace {\mathbf H}_{i} {\mathbf C}_{il}^{T}
\]
where $Y_i'$ follows the baseline distribution $f_{{\boldsymbol\theta}_i}(y)$.


\footnotesize
\begin{eqnarray*}
	\frac{\partial l}{\partial {\boldsymbol\beta}_s} \cdot \frac{\partial l}{\partial {\boldsymbol\beta}_t^{T}} &=& \sum_{i=1}^n h_{is}(Y_{i})h_{it}(Y_{i}){\mathbf C}_{is} {\mathbf C}_{it}^T {\mathbf 1}_{\{Y_i\neq 0\}} +
	\sum_{i\neq j}h_{is}(Y_{i}) h_{jt}(Y_{j}) {\mathbf C}_{is} {\mathbf C}_{jt}^T {\mathbf 1}_{\{Y_i\neq 0\}}{\mathbf 1}_{\{Y_j\neq 0\}}\\
	& & +
	\sum_{i\neq j} h_{is}(Y_{i}){\mathbf C}_{is} {\mathbf D}_{jt}^{T}  {\mathbf 1}_{\{Y_i\neq 0\}}{\mathbf 1}_{\{Y_j= 0\}} 
	+
	\sum_{i\neq j} h_{jt}(Y_j) {\mathbf D}_{is}  {\mathbf C}_{jt}^{T} {\mathbf 1}_{\{Y_i= 0\}}{\mathbf 1}_{\{Y_j\neq 0\}}  \\
	& & +
	\sum_{i=1}^n {\mathbf D}_{is} {\mathbf D}_{it}^{T} {\mathbf 1}_{\{Y_i= 0\}}
	+\sum_{i\neq j}{\mathbf D}_{is} {\mathbf D}_{jt}^{T}{\mathbf 1}_{\{Y_i= 0\}} {\mathbf 1}_{\{Y_j= 0\}}
\end{eqnarray*}
\normalsize
Recall that $E_{is} = E\left[h_{is}(Y_{i}){\mathbf 1}_{\{Y_i\neq 0\}}\right]$. Denote $E_{ist} = E\left[h_{is}(Y_{i})h_{it}(Y_{i}){\mathbf 1}_{\{Y_i\neq 0\}}\right]$. Then
\footnotesize
\begin{eqnarray*}
	E\left(\frac{\partial l}{\partial {\boldsymbol\beta}_s} \cdot \frac{\partial l}{\partial {\boldsymbol\beta}_t^{T}}\right)
	&=& \sum_{i=1}^n E_{ist} {\mathbf C}_{is} {\mathbf C}_{it}^T +	\sum_{i\neq j} E_{is} E_{jt} {\mathbf C}_{is} {\mathbf C}_{jt}^T 
	+
	\sum_{i\neq j} P_j E_{is} {\mathbf C}_{is} {\mathbf D}_{jt}^{T} +
	\sum_{i\neq j} P_i E_{jt} {\mathbf D}_{is} {\mathbf C}_{jt}^{T}\\
	& & +
	\sum_{i=1}^n P_{i}{\mathbf D}_{is} {\mathbf D}_{it}^{T}
	+\sum_{i\neq j}P_{i}P_{j}{\mathbf D}_{is} {\mathbf D}_{jt}^{T}\\
	&=&  \sum_{i=1}^n E_{ist}  {\mathbf C}_{is}{\mathbf C}_{it}^{T}  +\left[\sum_{i=1}^n E_{is}{\mathbf C}_{is}\right] \left[\sum_{i=1}^n E_{it}{\mathbf C}_{it}\right]^{T} - \sum_{i=1}^n E_{is}E_{it}{\mathbf C}_{is}{\mathbf C}_{it}^{T}\\
	& &+\left[\sum_{i=1}^n E_{is}{\mathbf C}_{is}\right] \left[\sum_{i=1}^n P_{i}{\mathbf D}_{it}\right]^{T}-\sum_{i=1}^n P_{i}E_{is}{\mathbf C}_{is}{\mathbf D}_{it}^{T}\\
	& & + \left[\sum_{i=1}^n P_{i}{\mathbf D}_{is}\right] \left[\sum_{i=1}^n E_{it}{\mathbf C}_{it}\right]^{T}-\sum_{i=1}^n P_{i}E_{it}{\mathbf D}_{is}{\mathbf C}_{it}^{T} + \sum_{i=1}^n P_{i}{\mathbf D}_{is} {\mathbf D}_{it}^{T}\\
	& & + \left[\sum_{i=1}^n P_i  {\mathbf D}_{is} \right]\cdot \left[\sum_{i=1}^n P_i{\mathbf D}_{it}\right]^{T}- \sum_{i=1}^n P_i^2 {\mathbf D}_{is} {\mathbf D}_{it}^{T}\\
	&=& \left[\sum_{i=1}^n E_{is}{\mathbf C}_{is} + \sum_{i=1}^n P_i  {\mathbf D}_{is}\right] \left[\sum_{i=1}^n E_{it}{\mathbf C}_{it} + \sum_{i=1}^n P_i  {\mathbf D}_{it} \right]^{T}\\
	& & + \sum_{i=1}^n E_{ist}  {\mathbf C}_{is}{\mathbf C}_{it}^{T} - \sum_{i=1}^n E_{is}E_{it}{\mathbf C}_{is}{\mathbf C}_{it}^{T}\\
	& & - \sum_{i=1}^n P_{i}E_{is}{\mathbf C}_{is}{\mathbf D}_{it}^{T} - \sum_{i=1}^n P_{i}E_{it}{\mathbf D}_{is}{\mathbf C}_{it}^{T} + \sum_{i=1}^n P_{i} (1-P_i) {\mathbf D}_{is} {\mathbf D}_{it}^{T} 
\end{eqnarray*}
\normalsize
Denote $e_{is} = E\left[ \partial \log f_{\boldsymbol\theta_i}(Y_i')/\partial \theta_{is}\right]$ and
\[
e_{ist} = E\left[ \frac{\partial \log f_{\boldsymbol\theta_i}(Y_i')}{\partial \theta_{is}} \cdot \frac{\partial \log f_{\boldsymbol\theta_i}(Y_i')}{\partial \theta_{it}} \right]
\] 
It can be verified that 
\[
E_{ist} = (1-\phi_i) e_{ist} - (1-\phi_i) p_0(\boldsymbol\theta_i) \cdot \frac{\partial \log p_0(\boldsymbol\theta_i)}{\partial \theta_{is}} \cdot \frac{\partial \log p_0(\boldsymbol\theta_i)}{\partial \theta_{it}}
\]
Recall that
\begin{eqnarray*}
	E_{is} &=& (1-\phi_i) e_{is} - (1-\phi_i) p_0({\boldsymbol\theta}_i) \frac{\partial \log p_0({\boldsymbol\theta_i})}{\partial \theta_{is}}\\
	{\mathbf D}_{is} &=& \frac{(1-\phi_i) p_0({\boldsymbol\theta}_i)}{P_{i}} \cdot \frac{\partial \log p_0({\boldsymbol\theta}_i)}{\partial \theta_{is}} {\mathbf C}_{is}
\end{eqnarray*}
It can be verified that $E_{is}{\mathbf C}_{is} + P_i  {\mathbf D}_{is} = (1-\phi_i) e_{is}{\mathbf C}_{is}$ and \begin{eqnarray*}
& & - E_{is}E_{it}{\mathbf C}_{is}{\mathbf C}_{it}^{T} -  P_{i}E_{is}{\mathbf C}_{is}{\mathbf D}_{it}^{T} - P_{i}E_{it}{\mathbf D}_{is}{\mathbf C}_{it}^{T} +  P_{i} (1-P_i) {\mathbf D}_{is} {\mathbf D}_{it}^{T}\\
&=& (1-\phi_i)^2 \left[ - e_{is} e_{it} + \frac{p_0^2({\boldsymbol\theta}_i)}{P_i} \frac{\partial \log p_0({\boldsymbol\theta}_i)}{\partial \theta_{is}}\cdot \frac{\partial \log p_0({\boldsymbol\theta}_i)}{\partial \theta_{it}}\right] {\mathbf C}_{is} {\mathbf C}_{it}^T
\end{eqnarray*}
Therefore we obtain the simplified formula:
\begin{eqnarray*}
	E\left(\frac{\partial l}{\partial {\boldsymbol\beta}_s} \cdot \frac{\partial l}{\partial {\boldsymbol\beta}_t^{T}}\right) &=& \left[\sum_{i=1}^n (1-\phi_i) e_{is} {\mathbf C}_{is}\right] \cdot \left[\sum_{i=1}^n (1-\phi_i) e_{it} {\mathbf C}_{it}\right]^T\\
	& & -\ \sum_{i=1}^n (1-\phi_i)^2 e_{is} e_{it} {\mathbf C}_{is} {\mathbf C}_{it}^T + \sum_{i=1}^n (1-\phi_i) e_{ist} {\mathbf C}_{is} {\mathbf C}_{it}^T\\
	& & -\ \sum_{i=1}^n \frac{\phi_i (1-\phi_i) p_0({\boldsymbol\theta}_i)}{\phi_i + (1-\phi_i) p_0({\boldsymbol\theta}_i)} \cdot \frac{\partial \log p_0({\boldsymbol\theta}_i)}{\partial \theta_{is}} \cdot \frac{\partial \log p_0({\boldsymbol\theta}_i)}{\partial \theta_{it}} {\mathbf C}_{is} {\mathbf C}_{it}^T
\end{eqnarray*}
Note that there is no ${\mathbf D}_{is}$ in the simplified formula and $s=t$ is allowed in the above formula. 
\hfill{$\Box$}

\noindent\medskip
{\bf Proof of Theorem~\ref{thm:fisher}:}
Under regularity conditions, $e_{is} = 0$ for $i=1, \ldots, n$ and $s=1, \ldots, b$. Then the formulas in Theorem~\ref{thm:fisher.general} are simplified, including
\footnotesize
\begin{eqnarray*}
E\left(\frac{\partial l}{\partial {\boldsymbol\beta}_s} \cdot \frac{\partial l}{\partial {\boldsymbol\beta}_t^{T}}\right) &=& \sum_{i=1}^n (1-\phi_i) e_{ist} {\mathbf C}_{is} {\mathbf C}_{it}^T - \sum_{i=1}^n \frac{\phi_i (1-\phi_i) p_0({\boldsymbol\theta}_i)}{\phi_i + (1-\phi_i) p_0({\boldsymbol\theta}_i)} \cdot \frac{\partial \log p_0({\boldsymbol\theta}_i)}{\partial \theta_{is}} \cdot \frac{\partial \log p_0({\boldsymbol\theta}_i)}{\partial \theta_{it}} {\mathbf C}_{is} {\mathbf C}_{it}^T\\
&=& \sum_{i=1}^n (1-\phi_i) \left[e_{ist}  - \frac{\phi_i  p_0({\boldsymbol\theta}_i)}{\phi_i + (1-\phi_i) p_0({\boldsymbol\theta}_i)} \cdot \frac{\partial \log p_0({\boldsymbol\theta}_i)}{\partial \theta_{is}} \cdot \frac{\partial \log p_0({\boldsymbol\theta}_i)}{\partial \theta_{it}}\right] {\mathbf C}_{is} {\mathbf C}_{it}^T
\end{eqnarray*}
\normalsize
\hfill{$\Box$}

\subsection{Additional Lemmas and Theorems}\label{sec:additional_lemma}

\begin{lemma}\label{lemma:digamma}
	If $Y'$ follows Negative Binomial~$(r, p)$ with pmf 
    \[
    f_{\boldsymbol\theta}(y) = \frac{\Gamma(y+r)}{\Gamma(y+1) \Gamma(r)} p^{y}(1-p)^{r}\]
    $y \in \{0, 1, 2, \ldots\}$, and parameters $\boldsymbol\theta = (r, p) \in (0, \infty)\times [0,1]$, then 
    \[
    E\left(\partial\log f_{\boldsymbol\theta}(Y')/\partial r\right) = 0, \> E\left(\partial\log f_{\boldsymbol\theta}(Y')/\partial p\right) = 0
    \]
    and
	\begin{eqnarray*}
		E\left[\frac{\partial \log f_{\boldsymbol\theta}(Y')}{\partial r}\cdot \frac{\partial \log f_{\boldsymbol\theta}(Y')}{\partial r}\right] &=& E\left[\Psi^2(Y'  + r)\right] - \left[\log(1-p) - \Psi(r)\right]^2\\
		E\left[\frac{\partial \log f_{\boldsymbol\theta}(Y')}{\partial r}\cdot \frac{\partial \log f_{\boldsymbol\theta}(Y')}{\partial p}\right] &=& \frac{1}{1-p}\\
		E\left[\frac{\partial \log f_{\boldsymbol\theta}(Y')}{\partial p}\cdot \frac{\partial \log f_{\boldsymbol\theta}(Y')}{\partial p}\right] &=& 
		\frac{r}{p (1-p)^2} 
	\end{eqnarray*}
	where $\Psi(\cdot) = \Gamma'(\cdot)/\Gamma(\cdot)$ is the digamma function. 
\end{lemma}

\medskip\noindent
{\bf Proof of Lemma~\ref{lemma:digamma}:}
With the pmf $f_{\boldsymbol\theta}(y)$ and parameters $\boldsymbol\theta = (r, p)$, we have
\begin{eqnarray*}
	\log f_{\boldsymbol\theta}(y) &=& \log\Gamma(y+r) - \log\Gamma(y+1) - \log\Gamma(r) + y\log p + r\log(1-p)\\
	\frac{\partial\log f_{\boldsymbol\theta}(y)}{\partial r} &=& \Psi(y+r)-\Psi(r)+\log(1-p)\\
	\frac{\partial\log f_{\boldsymbol\theta}(y)}{\partial p} &=& \frac{y}{p}-\frac{r}{1-p}
\end{eqnarray*}
where $\Psi(\cdot) = \Gamma'(\cdot)/\Gamma(\cdot)$ is known as the {\it digamma} function.

If $Y' \sim f_{\boldsymbol\theta}(y)$, then $E(Y') = pr/(1-p)$ and $E\left(\partial\log f_{\boldsymbol\theta}(Y')/\partial p\right) = E(Y')/p - r/(1-p) = 0$. According to Example~3 in \cite{aldirawi2021modeling}, we have $E\left[\Psi(Y'+r)\right] = \Psi(r) - \log(1-p)$  and $E\left(\partial\log f_{\boldsymbol\theta}(Y')/\partial r\right) = E\left[\Psi(Y'+r)\right] - \Psi(r) + \log(1-p) = 0$.
Recall that $\Gamma(y) = \int_0^\infty t^{y-1} e^{-t} dt$ and $\Gamma'(y) = \int_0^\infty t^{y-1} e^{-t} \log t dt$ for $y>0$.  Then 
\begin{eqnarray*}
	E\left[Y'\Psi(Y'+r)\right] &=& \sum_{y=0}^\infty y\frac{\Gamma'(y+r)}{\Gamma(y+r)}\cdot \frac{\Gamma(y+r)}{\Gamma(y+1) \Gamma(r)}p^y (1-p)^r\\
	&=& \frac{(1-p)^r}{\Gamma(r)} \sum_{y=1}^\infty \frac{p^y}{(y-1)!} \Gamma'(y+r) \\
	(\mbox{replace }y\mbox{ with }y+1)	&=& \frac{p(1-p)^r}{\Gamma(r)} \sum_{y=0}^\infty \frac{p^y}{y!} \Gamma'(y+r+1)\\
	&=& \frac{p(1-p)^r}{\Gamma(r)} \sum_{y=0}^\infty \frac{p^y}{y!} \int_0^\infty t^{y+r} e^{-t}\log tdt\\
	&=& \frac{p(1-p)^r}{\Gamma(r)} \int_0^\infty \left(\sum_{y=0}^\infty \frac{(pt)^y}{y!} e^{-pt}\right) \cdot t^{r} e^{-t(1-p)} \log t dt\\ 	
	&=& \frac{p(1-p)^r}{\Gamma(r)} \int_0^\infty t^{r} e^{-t(1-p)} \log t dt \\ 	
	(\mbox{let }s=(1-p)t)	&=& \frac{p}{(1-p)\Gamma(r)} \int_0^\infty s^{r} e^{-s}\left[\log s - \log(1-p)\right] ds \\	
	&=& \frac{p}{(1-p)\Gamma(r)} \left[\int_0^\infty s^{r} e^{-s}\log s ds - \log(1-p) \int_0^\infty s^{r} e^{-s}  ds\right]\\
	&=& \frac{p}{(1-p)\Gamma(r)} \left[\Gamma'(r+1) - \log(1-p) \Gamma(r+1)\right]\\
	&=& \frac{pr}{1-p}\left[\Psi(r+1) - \log(1-p)\right] \>\>\> (\mbox{since }\Gamma(r+1)=r\Gamma(r))
\end{eqnarray*}
Therefore,
\begin{eqnarray*}
	E\left[\frac{\partial \log f_{\boldsymbol\theta}(Y')}{\partial r}\cdot \frac{\partial \log f_{\boldsymbol\theta}(Y')}{\partial r}\right] &=& {\rm Var} (\Psi(Y'+r)) \\
	&=& E\left[\Psi(Y'+r)^2\right] - \left[\Psi(r) - \log(1-p)\right]^2\\
E\left[\frac{\partial \log f_{\boldsymbol\theta}(Y')}{\partial r}\cdot \frac{\partial \log f_{\boldsymbol\theta}(Y')}{\partial p}\right] &=& {\rm Cov}\left(\Psi(Y'+r), \frac{Y'}{p}\right)\\
&=& \frac{1}{p} E\left[Y'\Psi(Y'+r)\right] - \frac{r}{1-p} \left[\Psi(r) - \log (1-p)\right]\\
&=& \frac{r}{1-p}\left[\Psi (r+1) - \log (1-p)\right] - \frac{r}{1-p}\left[\Psi(r) - \log(1-p)\right]\\
&=& \frac{r}{1-p} \left[\Psi(r+1) - \Psi(r)\right]\\
&=& \frac{r}{1-p} \cdot \frac{1}{r}\\
&=& \frac{1}{1-p}\\
E\left[\frac{\partial \log f_{\boldsymbol\theta}(Y')}{\partial p} \cdot \frac{\partial \log f_{\boldsymbol\theta}(Y')}{\partial p}\right] &=& {\rm Var} \left(\frac{Y'}{p}\right)\\
&=& \frac{1}{p^2} \cdot \frac{rp}{(1-p)^2}\\
&=& \frac{r}{p(1-p)^2}
\end{eqnarray*}
\hfill{$\Box$}

\section{Additional Examples}\label{sec:examples}

\begin{example}\label{ex:zap_loglog} {\bf PH with loglog link}\quad {\rm
The Poisson hurdle (PH) regression model proposed by \cite{mullahy1986specification} was actually different. The baseline distribution is still Poisson$(\theta_i)$ with log link $h(\theta_i) = \log(\theta_i) = {\mathbf B}_i^T \boldsymbol\beta$, but loglog link $g(\phi_i) = \log(-\log \phi_i) = {\mathbf G}_i^T \boldsymbol\gamma$ was used for $\phi_i$. We still have ${\mathbf C}_{i} = \theta_i {\mathbf B}_i$ but ${\mathbf H}_i = (g^{-1})'({\mathbf G}_i^T \boldsymbol\gamma) {\mathbf G}_i = \phi_i \log\phi_i {\mathbf G}_i$. According to Theorem~\ref{thm:fisher.h}, the Fisher information matrix is given by $E\left(\frac{\partial l}{\partial \boldsymbol{\gamma}}  \frac{\partial l}{\partial \boldsymbol{\gamma}^{T}}\right) = \sum_{i=1}^n  \frac{\phi_i (\log\phi_i)^2}{1-\phi_i} {\mathbf G}_i {\mathbf G}_i^T$, $E\left(\frac{\partial l}{\partial \boldsymbol{\gamma}} \frac{\partial l}{\partial \boldsymbol{\beta}^{T}}\right) = 0$, and $E\left(\frac{\partial l}{\partial {\boldsymbol\beta}} \frac{\partial l}{\partial {\boldsymbol\beta}^{T}}\right) = \sum_{i=1}^n \frac{(1-\phi_i) \theta_i (1-e^{-\theta_i} - \theta_i e^{-\theta_i})}{(1-e^{-\theta_i})^2} {\mathbf B}_{i} {\mathbf B}_{i}^T$.
\hfill{$\Box$}
}\end{example}

\begin{example}\label{ex:zip} {\bf ZIP with logit link}\quad {\rm
A zero-inflated Poisson (ZIP) regression model was used by \cite{lambert1992zero} for analyzing the number of defects on printed wiring boards. The baseline distribution is Poisson$(\theta_i)$
with logit link $g(\phi_i) = \log(\phi_i/(1-\phi_i)) = {\mathbf G}_i^T \boldsymbol\gamma$ and log link $h(\theta_i) = \log(\theta_i) = {\mathbf B}_i^T \boldsymbol\beta$.
According to Theorem~\ref{thm:fisher}, the Fisher information matrix for this ZIP regression model is given by   
\begin{eqnarray*}
E\left(\frac{\partial l}{\partial \boldsymbol{\gamma}} \cdot \frac{\partial l}{\partial \boldsymbol{\gamma}^{T}}\right) 
&=&
\sum_{i=1}^n  \frac{\phi_i^2 (1-\phi_i) (1-e^{-\theta_i})}{\phi_i + (1-\phi_i) e^{-\theta_i}}   {\mathbf G}_i {\mathbf G}_i^T\\
E\left(\frac{\partial l}{\partial \boldsymbol{\gamma}} \cdot \frac{\partial l}{\partial \boldsymbol{\beta}^{T}}\right)
&=& 
- \sum_{i=1}^n \frac{\phi_i (1-\phi_i) \theta_i e^{-\theta_i}}{\phi_i + (1-\phi_i) e^{-\theta_i}} {\mathbf G}_{i} {\mathbf B}_{i}^{T}\\
E\left(\frac{\partial l}{\partial {\boldsymbol\beta}} \cdot \frac{\partial l}{\partial {\boldsymbol\beta}^{T}}\right) &=& \sum_{i=1}^n \frac{(1-\phi_i) \theta_i [\phi_i + (1-\phi_i - \theta_i \phi_i) e^{-\theta_i}]}{\phi_i + (1-\phi_i) e^{-\theta_i}} {\mathbf B}_{i} {\mathbf B}_{i}^T
\end{eqnarray*}	
\hfill{$\Box$}
}\end{example}

\begin{example}\label{ex:ZINB_fixed_r}{\bf ZINB with fixed $r$}\quad {\rm
\cite{raihan2019estimation} proposed a zero-inflated negative binomial (ZINB) regression model for analyzing bicycle crashes in urban areas. In our notations, the baseline distribution is a negative binomial with fixed $r>0$ and parameter $\theta_i \in [0,1]$ and pmf
$f_{\theta_i}(y)= \frac{\Gamma(y+r)}{\Gamma(y+1) \Gamma(r)} \theta_i^{y}(1-\theta_i)^{r}$, $y \in \{0, 1, 2, \ldots\}$ and $i=1, \ldots, n$. Then $p_0(\theta_i) = (1-\theta_i)^r$, $\frac{\partial\log f_{\theta_i}(y)}{\partial \theta_i} = \frac{y}{\theta_i}-\frac{r}{1-\theta_i}$, $\frac{\partial\log p_0(\theta_i)}{\partial \theta_i} = -\frac{r}{1-\theta_i}$. If $Y_i' \sim f_{\theta_i}(y)$, then $E(Y_i') = \frac{\theta_i r}{1-\theta_i}$, ${\rm Var}(Y_i') = \frac{\theta_i r}{(1-\theta_i)^2}$, and thus $E\left(\frac{\partial\log f_{\theta_i}(Y_i')}{\partial \theta_i}\right) = 0$. 

In \cite{raihan2019estimation}, logit link was used for both $\phi_i$ and $\theta_i$. That is, $g(\phi_i) = \log(\phi_i/(1-\phi_i)) = {\mathbf G}_i^T \boldsymbol\gamma$ and $h(\theta_i) = \log(\theta_i/(1-\theta_i)) = {\mathbf B}_i^T \boldsymbol\beta$. Then ${\mathbf H}_i = (g^{-1})'({\mathbf G}_i^T \boldsymbol\gamma) {\mathbf G}_i = \phi_i (1-\phi_i) {\mathbf G}_i$ and ${\mathbf C}_{i} = (h^{-1})'({\mathbf B}_i^T \boldsymbol\beta) {\mathbf B}_i = \theta_i (1-\theta_i) {\mathbf B}_i$ in this case. Once the constant $r$ is given, the corresponding Fisher information matrix according to Theorem~\ref{thm:fisher} is given by  
\begin{eqnarray*}
E\left(\frac{\partial l}{\partial \boldsymbol{\gamma}} \cdot \frac{\partial l}{\partial \boldsymbol{\gamma}^{T}}\right) 
&=&
\sum_{i=1}^n  \frac{\phi_i^2 (1-\phi_i) [1-(1-\theta_i)^r]}{\phi_i + (1-\phi_i) (1-\theta_i)^r}   {\mathbf G}_i {\mathbf G}_i^T\\
E\left(\frac{\partial l}{\partial \boldsymbol{\gamma}} \cdot \frac{\partial l}{\partial \boldsymbol{\beta}^{T}}\right)
&=& 
- \sum_{i=1}^n \frac{\phi_i (1-\phi_i) r\theta_i (1-\theta_i)^r}{\phi_i + (1-\phi_i) (1-\theta_i)^r} {\mathbf G}_{i} {\mathbf B}_{i}^{T}\\
E\left(\frac{\partial l}{\partial {\boldsymbol\beta}} \cdot \frac{\partial l}{\partial {\boldsymbol\beta}^{T}}\right) &=& \sum_{i=1}^n \frac{(1-\phi_i) r \theta_i [\phi_i + (1-\phi_i - r\theta_i \phi_i) (1-\theta_i)^r]}{\phi_i + (1-\phi_i) (1-\theta_i)^r} {\mathbf B}_{i} {\mathbf B}_{i}^T
\end{eqnarray*}	
If the constant $r$ is unknown, the corresponding model is actually a special case of the ZINB regression model with flexible $r$ (see Example~\ref{ex:ZINBregression}).
}\hfill{$\Box$}
\end{example}

\section{Additional Tables}\label{sec:tables}

\begin{table}[ht]
\caption{ZIP Regression: Bootstrap Confidence Interval vs. Fisher Information Matrix Confidence Interval}
\label{ZIP.sim}
\begin{center}
\footnotesize
\begin{tabular}{|l|l|l|l|l|l|}
\hline \bf Parameter & \bf True Value & \multicolumn{2}{|l|} { \bf Bootstrap Cl } & \multicolumn{2}{|l|} { \bf Fisher-information CI } \\
\hline & & Confidence Interval & Length & Confidence Interval & Length \\
\hline $\gamma_0$& -2.1 & (-2.419, -1.959) &0.46 &( -2.385, -1.951)&0.434 \\
\hline $\gamma_1$&0.50 &(0.395, 0.614) &0.219 &(0.400, 0.668) &0.268\\
\hline $\gamma_2$&-0.20 &\bf (-0.221, -0.013) &0.208 &(-0.336, -0.123) &0.213 \\
\hline $\gamma_{3}$&0.70 &(0.653, 0.996) & 0.343&(0.613, 0.962) &0.349\\
\hline $\beta_{0}$&0 &(-0.012, 0.046) &0.058 &(-0.029, 0.039 &0.068\\
\hline $\beta_{1}$&-0.90 &(-0.910, -0.879) &0.031 &(-0.913, -0.882) &0.031\\
\hline $\beta_{2}$&0.11 &(0.099, 0.129) & 0.03&(0.097, 0.127) &0.03\\
\hline $\beta_{3}$&1.19 &(1.170, 1.201) &0.031&(1.175, 1.208) &0.033\\
\hline
\end{tabular}
\normalsize
\end{center}
\end{table}

\begin{table}[htbp]
\caption{Number of claims in the dataset}
\label{insuranceper}
\begin{center}
\resizebox{0.41\textwidth}{!}{
\begin{tabular}{| c| c |c|}
\hline
     \textbf{Occurrence} & \textbf{Frequency} & \textbf{Percentage}    \\
     \cline{1-3}
     0 & 63,232 & \bf93.18\%  \\
     \hline
     1 & 4,333 & 6.39\%    \\
     \hline
     2 & 271 & 0.40\%   \\
     \hline
     3 &  18& 0.03\%  \\
     \hline
     4 &  2 & 0.00\%         \\
     \hline
     Total &  67,856 &  100\%         \\
     \hline
 \end{tabular}
}
\end{center}
\end{table}

\begin{table}[htbp]
\caption{ZIBNB Regression Analysis estimation result for ``dataCar'' and the Fisher Information Matrix Confidence Interval for all the parameters}
\label{ZIBNB.FI.car}
\begin{center}
\scalebox{0.7}{
\begin{tabular}{|l|l|l|l|}
\hline \bf Parameter & \bf Estimated Value &  \multicolumn{2}{|l|} { \bf Fisher information CI } \\
\hline & &  Confidence Interval & $|\frac{Estimated Value}{Length}|$ \\
\hline $\gamma_0$ (intercept) & 0.1808 &(-0.2055, 0.5673)& 0.2340\\
\hline $\gamma_1$ (veh\_value) & 0.2500 &(0.0837, 0.4163)&  0.7518\\
\hline $\gamma_2$ (exposure) & 0.2121 &(-0.0152, 0.4395)& 0.4664 \\
\hline $\gamma_3$ (veh\_age) & 0.2799 &(0.1084, 0.4513) & 0.8163\\
\hline $\beta_{01}$ (intercept) & 8.9143 &
(-24.7776, 42.6063)&  0.1322 \\
\hline $\beta_{11}$ (veh\_value) & 0.0408 &
(-11.6712, 11.7527)&  0.0017 \\
\hline $\beta_{21}$ (exposure) & 0.1476 &
(-37.6927, 37.9880) &  0.0019 \\
\hline $\beta_{31}$ (veh\_age) & -0.0248 &
(-26.8678  , 26.8180)&  0.0005\\
\hline $\beta_{02}$ (intercept) & 5.0849 &(-28.4380, 38.6079 )&  0.0758\\
\hline $\beta_{12}$ (veh\_value) & 0.3580  &
(-11.3479, 12.0641)&  0.0153\\
\hline $\beta_{22}$ (exposure) & 0.2519  &(-37.5010, 38.0049)&  0.0033\\
\hline $\beta_{32}$ (veh\_age) & 0.4232 &
(-26.3671, 27.2136)&  0.0078 \\
\hline $\beta_{03}$ (intercept) & 1.6625 & 
(1.2458, 2.0792)&  1.9948 \\
\hline $\beta_{13}$ (veh\_value) & -0.6275 &
(-0.8117, -0.4433)&  1.7037 \\
\hline $\beta_{23}$ (exposure) & -0.2062 &
(-0.5093, 0.0969)&  0.3401 \\
\hline $\beta_{33}$ (veh\_age) & -0.8862 &
(-1.0563, -0.7160 )&  2.6043 \\
\hline
\end{tabular}}
\end{center}
\end{table}

\begin{table}[htbp]
\caption{ZIBNB Regression: Fisher Information Matrix Confidence Interval}
\label{ZIBNB.FI2}
\begin{center}
\scalebox{0.7}{
\begin{tabular}{|l|l|l|l|}
\hline \bf Parameter & \bf Estimated Value &  \multicolumn{2}{|l|} { \bf Fisher-information CI } \\
\hline & &  Confidence Interval & $|\frac{Estimated Value}{Length}|$ \\
\hline $\gamma_0$ (intercept) & 0.0041 &(-0.5432, 0.5484)&  0.0037 \\
\hline $\gamma_1$ (hosp) & 0.0651 &(-0.1917, 0.3220)&  0.1267\\
\hline $\gamma_2$ (numchron) & -0.0684 &(-0.2588, 0.1219)&  0.1798  \\
\hline $\gamma_3$ (school) & -0.9608 &(-1.5778, -0.3437)& 0.7785 \\
\hline $\gamma_4$ (gender.male) & 0.0614 &(-0.4622, 0.5851)&  0.0586\\
\hline $\gamma_5$ (health.poor) & 0.0866 &(-0.5731, 0.7465 )&   0.0656 \\
\hline $\gamma_6$ (health.excellent) & 0.0930 &(-0.7989 , 0.9850 )&  0.0521  \\
\hline $\gamma_7$ (privins.yes) & 0.0203 &(-0.5204,  0.5610 )&  0.0187  \\
\hline $\beta_{01}$ (intercept) & 1.0043 &
(-0.5960 , 2.6047)&  0.3137  \\
\hline $\beta_{11}$ (hosp) & 0.2191 &
(-0.5566, 0.9949)&  0.1412 \\
\hline $\beta_{21}$ (numchron) & 0.2294 &
(-0.1983, 0.6572)&  0.2681 \\
\hline $\beta_{31}$ (school) & 0.2120 &
(0.0672 , 0.3569)&  0.7320  \\
\hline $\beta_{41}$ (gender.male) & 0.1957 &
(-0.8945 , 1.2859)&  0.0897\\
\hline $\beta_{51}$ (health.poor) & 0.2064 &
(-1.3804, 1.7933)&   0.0650\\
\hline $\beta_{61}$ (health.excellent) & 0.1955&
(-1.9859, 2.3770)&  0.0448  \\
\hline $\beta_{71}$ (privins.yes) & 0.2019 &
(-1.0890, 1.4929 )&  0.0782\\
\hline $\beta_{02}$ (intercept) & 1.0018 &(0.1570 , 1.8467 )&  0.5929\\
\hline $\beta_{12}$ (hosp) & 0.1801 &
(-0.4190, 0.7793)&   0.1503 \\
\hline $\beta_{22}$ (numchron) & 0.1727  &(-0.1392, 0.4846)&  0.2768  \\
\hline $\beta_{32}$ (school) & 0.2501 &
(0.1017, 0.3985 )&  0.8429 \\
\hline $\beta_{42}$ (gender.male) & 0.2077 &(-0.5589, 0.9744 )&  0.1354 \\
\hline $\beta_{52}$  (health.poor) & 0.1931 &(-0.8997 , 1.2861 )&  0.0883  \\
\hline $\beta_{62}$ (health.excellent) & 0.2055 &(-1.3762, 1.7872 )&   0.0649 \\
\hline $\beta_{72}$ (privins.yes) & 0.2016 &(-0.6234,  1.0266 )&  0.1221  \\
\hline $\beta_{03}$ (intercept) & 1.0007 & 
(-0.2595,  2.2611 )&   0.3970  \\
\hline $\beta_{13}$ (hosp) & 0.1159 &
(-0.1129, 0.3447 )&  0.2532 \\
\hline $\beta_{23}$ (numchron) & 0.1227 &
(-0.0289, 0.2744 )&  0.4045 \\
\hline $\beta_{33}$ (school) & 0.0711 &
(0.0003, 0.1418 )&  0.5026 \\
\hline $\beta_{43}$ (gender.male) & 0.0939 &
(-0.3064, 0.4943 )& 0.1172 \\
\hline $\beta_{53}$ (health.poor) & 0.1052 &(-0.5025,  0.7131)&  0.0866  \\
\hline $\beta_{63}$ (health.excellent) & 0.0953 &
(-0.6567, 0.8475)&   0.0633  \\
\hline $\beta_{73}$ (privins.yes) & 0.0988 &
(-0.4518, 0.6496 )&  0.0897\\
\hline
\end{tabular}}
\end{center}
\end{table}

\begin{table}
\caption{Model parameter estimates and AIC value after adding the interaction between \textbf{veh\_value} and \textbf{exposure} in Car data}
\label{additeractionCar}
\begin{center}
\footnotesize
\begin{tabular}{|l|l|}
\hline \bf Parameter & \bf Estimated Value \\
\hline $\gamma_0$ (intercept) & 0.2185 \\
\hline $\gamma_1$ (veh\_value) & 0.1207 \\
\hline $\gamma_2$ (exposure) & 0.0304 \\
\hline $\gamma_3$ (veh\_age) & 0.1837 \\
\hline $\gamma_4$ (veh\_value $\cdot$ exposure) & 0.0532 \\
\hline $\beta_{01}$ (intercept) & 8.9143 \\
\hline $\beta_{02}$ (veh\_value) & -0.1591 \\
\hline $\beta_{03}$ (exposure) & -0.0523 \\
\hline $\beta_{04}$ (veh\_age) & -0.2247 \\
\hline $\beta_{05}$ (veh\_value $\cdot$ exposure) & -0.0985\\
\hline $\beta_{11}$ (intercept) & 5.0838 \\
\hline $\beta_{12}$ (veh\_value) & 0.1558 \\
\hline $\beta_{13}$ (exposure) & 0.0512 \\
\hline $\beta_{14}$ (veh\_age) & 0.2201 \\
\hline $\beta_{15}$ (veh\_value $\cdot$ exposure) & 0.0964 \\
\hline $\beta_{21}$ (intercept) & 1.6649 \\
\hline $\beta_{22}$ (veh\_value) & -0.6229 \\
\hline $\beta_{23}$ (exposure) & -0.2047 \\
\hline $\beta_{24}$ (veh\_age) & -0.8797 \\
\hline $\beta_{25}$ (veh\_value $\cdot$ exposure) & -0.3854 \\
\hline \multicolumn{2}{|l|} { \bf AIC = \bf 28080.11 } \\
\hline
\end{tabular}
\normalsize
\end{center}
\end{table}

\begin{table}
\caption{Final model parameter estimates after applying variable selection in Car data}
\label{variable.select.ca4}
\begin{center}
\begin{tabular}{|l|l|}
\hline \bf Parameter & \bf Estimated Value \\
\hline $\gamma_1$ (veh\_value) & 0.201055033 \\
\hline $\beta_{01}$ (intercept) & 8.999340196 \\
\hline $\beta_{02}$ (intercept) & 5.043807414 \\
\hline $\beta_{12}$ (veh\_value) & 1.670562328  \\
\hline $\beta_{22}$ (exposure) & 0.234485789    \\
\hline $\beta_{32}$ (veh\_age) & 0.244878768   \\
\hline $\beta_{03}$ (intercept) & 1.997990182   \\
\hline $\beta_{13}$ (veh\_value) & -0.003646235 \\
\hline $\beta_{33}$ (veh\_age) & -0.005219415  \\
\hline \multicolumn{2}{|l|} { \bf AIC = \bf15433.46 } \\
\hline
\end{tabular}
\end{center}
\end{table}

\begin{table}
\caption{AIC using different link functions for $\phi$ for Car data.}
\label{AIC-car}
\begin{center}
\resizebox{0.92\textwidth}{!}{
\begin{tabular}{| c| c |c |c| c|}
\hline
     \textbf{Distribution} & \textbf{ logit}  & \textbf{ probit} & \textbf{ log-log} &  \textbf{c-log-log}  \\
     \cline{1-5}
      Poisson Hurdle(PH) & 
      34843.82 &  34824.59 & 34848.73 & 34808.39  \\
     \hline
      Negative Binomial Hurdle(NBH) &  
      34847.08 & 34827.82 & 34851.98 & 34811.63 \\
     \hline
     Negative Binomial Hurdle, r is fixed (NBH-r) &  
     34849.06 & 34829.07 & 34855.15 & 34813 \\
     \hline
     Beta Binomial Hurdle(BBH) & 
     37618.78 & 34834.75 & 34857.92 & 34818.15 \\
    \hline
    Beta Binomial Hurdle, $\alpha$, $\beta$ are fixed(BBH-ab) & 34856.28 & 34845.2 & 34863.07 & 34822.57 \\
    \hline
     Beta Binomial Hurdle, n is fixed(BBH-n) &  
     34855.05 & 34919.03 & 34870.07  & 34824.52 \\
     \hline
     Beta Negative Binomial Hurdle(BNBH) &  
     38637.04  & 39786.18 & 38270.16 & 38705.61\\
     \hline
     Zero-inflated Poisson(ZIP) & 
     34742.09 & 34743.26  & 34747.86 & 34737.39\\
     \hline
     Zero-inflated Negative Binomial(ZINB) &
     34715.56  & 34714.35 &  34739.48 & 34716.81   \\
     \hline
     Zero-inflated Negative Binomial, r is fixed (ZINB-r) &  34728.43  & 34854.09 & 34726.63 & 34729.93   \\
     \hline
     Zero-inflated Beta Binomial(ZIBB) & 
     34870.84 & 34806.34 & 34726.89 & 34792.98   \\
     \hline
     Zero-inflated Beta Binomial, $\alpha$, $\beta$ are fixed (ZIBB-ab) &  
     34768.02 & 34734.77 & 34734.63 & 34737.9  \\
     \hline 
    Zero-inflated Beta Binomial, n is fixed(ZIBB-n) &  
    35772.09 &  34518.9 & 34749.32  & 34757.92\\
     \hline
    Zero-inflated Beta Negative Binomial(ZIBNB) & 
    \bf 30305.09 & 34854.29 & 38625.81 & 33123.87\\
     \hline     
 \end{tabular}
}
\end{center}
\end{table}

\begin{table}
\caption{BIC using different link functions for $\phi$ for Car data.}
\label{BIC-car}
\begin{center}
\resizebox{0.92\textwidth}{!}{
\begin{tabular}{| c| c |c |c| c|}
\hline
     \textbf{Distribution} & \textbf{ logit}  & \textbf{ probit} & \textbf{ log-log} &  \textbf{c-log-log}  \\
     \cline{1-5}
      Poisson Hurdle(PH) & 
      34916.82 &  34897.59 & 34921.73 & 34881.4  \\
     \hline
      Negative Binomial Hurdle(NBH) &  
      34956.58 & 34937.32 & 34961.49 & 34921.13 \\
     \hline
     Negative Binomial Hurdle, r is fixed (NBH-r) &  
     34958.56 & 34938.57 & 34964.65 & 34922.5 \\
     \hline
     Beta Binomial Hurdle(BBH) & 
     37764.78 & 34980.75 & 35003.92 & 34964.15 \\
    \hline
    Beta Binomial Hurdle, $\alpha$, $\beta$ are fixed(BBH-ab) & 35002.28 & 34991.21 & 35009.07 & 34968.57 \\
    \hline
     Beta Binomial Hurdle, n is fixed(BBH-n) &   
     35001.05 & 35065.03 & 35016.07  & 34970.52 \\
     \hline
     Beta Negative Binomial Hurdle(BNBH) &  
     38783.04  & 39932.18 & 38416.16 & 38851.61\\
     \hline
     Zero-inflated Poisson(ZIP) &  
     34815.09 & 34816.26  & 34820.86 & 34810.39\\
     \hline
     Zero-inflated Negative Binomial(ZINB) &
     34825.06 & 34823.85 & 34848.99 & 34826.31   \\
     \hline
     Zero-inflated Negative Binomial, r is fixed (ZINB-r) &  34837.93  & 34963.59 & 34836.13 & 34839.43  \\
     \hline
     Zero-inflated Beta Binomial(ZIBB) &  
     35016.84 & 34952.35 & 34872.89 & 34938.99   \\
     \hline
     Zero-inflated Beta Binomial, $\alpha$, $\beta$ are fixed (ZIBB-ab) &  
     34914.02 & 34880.77 & 34880.64 & 34883.91  \\
     \hline 
    Zero-inflated Beta Binomial, n is fixed(ZIBB-n) &   
    35918.09 &  34664.91 & 34895.32 & 34903.92 \\
     \hline
    Zero-inflated Beta Negative Binomial(ZIBNB) & 
    \bf 30451.09 & 35000.29 & 38771.81 & 33269.87\\
     \hline     
 \end{tabular}
}
\end{center}
\end{table}

\begin{table}
\caption{Final model using variable selection for DebTrivedi data}
\label{Varselect.debtrivedi}
\begin{center}
\resizebox{0.45\textwidth}{!}{ 
\begin{tabular}{|l|l|}
\hline \bf Parameter & \bf Estimated Value \\
\hline $\gamma_0$ (intercept) & -10.7939 \\
\hline $\gamma_1$ (hosp) & -3.8659\\
\hline $\gamma_2$ (numchron) & -19.0594 \\
\hline $\gamma_3$ (school) & -120.4984\\
\hline $\gamma_4$ (gender.male) & -4.2823\\
\hline $\gamma_5$ (health.poor) & -1.4146 \\
\hline $\gamma_6$ (health.excellent) &  -0.6929  \\
\hline $\gamma_7$ (privins.yes) & -8.9602  \\
\hline $\beta_{01}$ (intercept) &  -0.4646\\
\hline $\beta_{21}$ (numchron) & 0.0287\\
\hline $\beta_{31}$ (school) &  -6.4949 \\
\hline $\beta_{41}$ (gender.male) &  -0.3788 \\
\hline $\beta_{51}$ (health.poor) & 0.5855\\
\hline $\beta_{61}$ (health.excellent) & -0.1386  \\
\hline $\beta_{71}$ (privins.yes) & -0.9668 \\
\hline $\beta_{12}$ (hosp) &  -2.9233 \\
\hline $\beta_{22}$ (numchron) & 2.2960  \\
\hline $\beta_{32}$ (school) & 21.5656 \\
\hline $\beta_{42}$ (gender.male) & 1.2154 \\
\hline $\beta_{52}$  (health.poor) &  -0.1098  \\
\hline $\beta_{62}$ (health.excellent) & 0.6368\\
\hline $\beta_{03}$ (intercept) & 1.2110 \\
\hline $\beta_{13}$ (hosp) & 3.6681 \\
\hline $\beta_{23}$ (numchron) & 3.2773 \\
\hline $\beta_{33}$ (school) & 18.2636 \\
\hline \multicolumn{2}{|l|} { \bf AIC = \bf1151.32} \\
\hline
\end{tabular}
}
\end{center}
\end{table}

\begin{table}
\caption{AIC using different link functions for $\phi$ for medical care data.}
\label{AIC-deb}
\begin{center}
\resizebox{0.92\textwidth}{!}{
\begin{tabular}{| c| c |c |c| c|}
\hline
     \textbf{Distribution} & \textbf{ logit}  & \textbf{ probit} & \textbf{ log-log} &  \textbf{c-log-log}  \\
     \cline{1-5}
      Poisson Hurdle(PH) & 30866.61 &  30881.41 & 30902.25 & 30863.57  \\
     \hline
      Negative Binomial Hurdle(NBH) &  24241 & 24255.82 & 24222.89 & 24184.17 \\
     \hline
     Negative Binomial Hurdle, r is fixed (NBH-r) &  24224.16 & 24238.96 & 24259.79 & 24221.08 \\
     \hline
     Beta Binomial Hurdle(BBH) & 36569.08 & 28337.91 & 28337.91 & 33509.72 \\
    \hline
    Beta Binomial Hurdle, $\alpha$, $\beta$ are fixed(BBH-ab) & 24240.16 & 27933.45 & 29179.32 & 35415.39 \\
    \hline
     Beta Binomial Hurdle, n is fixed(BBH-n) &   33243.2 & 30203.52 & 31724.48  & 31965.07 \\
     \hline
     Beta Negative Binomial Hurdle(BNBH) &  33560.74  & 36162.87 & 26461.78 & 26401.27\\
     \hline
     Zero-inflated Poisson(ZIP) &  30865.86 & 30879.77  & 30898.96 & 30863.04\\
     \hline
     Zero-inflated Negative Binomial(ZINB) &  24178.17  & 24220.95 & 24177.39 & 24178.71   \\
     \hline
     Zero-inflated Negative Binomial, r is fixed (ZINB-r) &  24366.48  & 24250.94 & 24376.16 & 24237.15   \\
     \hline
     Zero-inflated Beta Binomial(ZIBB) &  24359.26 & 25965.9 & 28683.54 & 24195   \\
     \hline
     Zero-inflated Beta Binomial, $\alpha$, $\beta$ are fixed (ZIBB-ab) &  24752.54 & 24240.89 & 24237.65 & 24248.15   \\
     \hline 
    Zero-inflated Beta Binomial, n is fixed(ZIBB-n) &   24195.81 &  24255.71 & 24194.55  & 33127.53 \\
     \hline
    Zero-inflated Beta Negative Binomial(ZIBNB) & 24461.52 & \bf 17897.61 & 22756.67 & 21834.01\\
     \hline     
 \end{tabular}
}
\end{center}
\end{table}

\begin{table}
\caption{BIC using different link functions for $\phi$ for medical care data.}
\label{BIC-deb}
\begin{center}
\resizebox{0.92\textwidth}{!}{
\begin{tabular}{| c| c |c |c| c|}
\hline
     \textbf{Distribution} & \textbf{ logit}  & \textbf{ probit} & \textbf{ log-log} &  \textbf{c-log-log}  \\
     \cline{1-5}
      Poisson Hurdle(PH) & 30968.87 &  30983.66 & 31004.5 & 30965.82  \\
     \hline
      Negative Binomial Hurdle(NBH) &  24394.38 & 24409.2 & 24376.27 & 24337.55 \\
     \hline
     Negative Binomial Hurdle, r is fixed (NBH-r) &  24377.53 & 24392.33 & 24413.17 & 24374.45 \\
     \hline
     Beta Binomial Hurdle(BBH) & 36773.59 & 28542.41 & 28542.41 & 33714.22 \\
    \hline
    Beta Binomial Hurdle, $\alpha$, $\beta$ are fixed(BBH-ab) & 24444.66 & 28137.95 & 29383.82 & 35619.9 \\
    \hline
     Beta Binomial Hurdle, n is fixed(BBH-n) &   33447.7 & 30408.02 & 31928.98  & 32169.57 \\
     \hline
     Beta Negative Binomial Hurdle(BNBH) &  33765.24  & 36367.37 & 26666.28 & 26605.77\\
     \hline
     Zero-inflated Poisson(ZIP) &  30968.12 & 30982.02  & 31001.21 & 30965.29\\
     \hline
     Zero-inflated Negative Binomial(ZINB) &  24331.55  & 24374.33 & 24330.77 & 24332.09   \\
     \hline
     Zero-inflated Negative Binomial, r is fixed (ZINB-r) &  24519.85  & 24404.31 & 24529.54 & 24390.53  \\
     \hline
     Zero-inflated Beta Binomial(ZIBB) &  24563.77 & 26170.4 & 28888.04 & 24399.5   \\
     \hline
     Zero-inflated Beta Binomial, $\alpha$, $\beta$ are fixed (ZIBB-ab) &  24957.05 &  24445.39 & 24442.15 & 24452.65   \\
     \hline 
    Zero-inflated Beta Binomial, n is fixed(ZIBB-n) &   24400.31 & 24460.22 & 24399.05 & 33332.03 \\
     \hline
    Zero-inflated Beta Negative Binomial(ZIBNB) & 24666.02 & \bf 18102.11 & 22961.17 & 22038.51\\
     \hline     
 \end{tabular}
}
\end{center}
\end{table}

\end{document}